\documentclass[11pt]{article}

\usepackage{fullpage}
\usepackage[utf8]{inputenc}
\usepackage[T1]{fontenc}
\usepackage{lmodern}
\usepackage{microtype}
\usepackage[dvipsnames]{xcolor}
\definecolor{DarkBlue}{rgb}{0.1,0.1,0.5}
\definecolor{DarkGreen}{rgb}{0.075,0.375,0.075}
\usepackage{amsmath,amssymb,amsfonts}
\usepackage{graphicx}
\usepackage{booktabs}
\usepackage{colortbl}
\usepackage{multirow}
\usepackage{float}
\usepackage{subcaption}
\usepackage{placeins}
\usepackage{pifont}
\usepackage{enumitem}
\usepackage{listings}
\usepackage[most]{tcolorbox}
\usepackage{etoolbox}
\usepackage{titlesec}
\usepackage{caption}
\usepackage[numbers,sort&compress,round]{natbib}
\usepackage{xurl}
\usepackage[colorlinks=true,linkcolor=DarkBlue,citecolor=DarkGreen,urlcolor=DarkBlue]{hyperref}
\usepackage{doi}

\DisableLigatures[-]{encoding=T1,family=tt*}
\SetProtrusion{encoding=T1,family=lmtt}{-={0,0}}


\usepackage{amsmath,amsfonts,bm}

\def\eqref#1{equation~\ref{#1}}
\def\Eqref#1{Equation~\ref{#1}}

\def\1{\bm{1}}

\DeclareMathAlphabet{\mathsfit}{\encodingdefault}{\sfdefault}{m}{sl}
\SetMathAlphabet{\mathsfit}{bold}{\encodingdefault}{\sfdefault}{bx}{n}

\newif\ifarxiv

\newcommand{\arxivonly}[1]{\ifarxiv#1\fi}

\arxivtrue

\titleformat{\paragraph}[runin]{\normalfont\normalsize\bfseries}{}{0pt}{}[.]
\titlespacing*{\paragraph}{0pt}{1.25ex plus .5ex minus .2ex}{0.6em}

\AtBeginEnvironment{tabular}{\small}
\makeatletter
\AtBeginEnvironment{table*}{\let\llap\@firstofone}
\makeatother
\makeatletter
\newsavebox{\arxiv@tabbox}
\let\arxiv@tabular\tabular
\let\arxiv@endtabular\endtabular
\renewenvironment{tabular}
  {\begin{lrbox}{\arxiv@tabbox}\arxiv@tabular}
  {\arxiv@endtabular\end{lrbox}%
   \ifdim\wd\arxiv@tabbox>\linewidth
     \resizebox{\linewidth}{!}{\usebox{\arxiv@tabbox}}%
   \else
     \usebox{\arxiv@tabbox}%
   \fi}
\makeatother

\ifarxiv
  \newcommand{\resourceLink}[3]{%
    \href{#1}{\raisebox{-0.21em}{#2}\,#3}}
  \newcommand{\arxivresources}{%
    \hypersetup{urlcolor=black}%
    \resourceLink{https://andrefcruz.github.io/preferences-as-text/}{\includegraphics[height=1.1em]{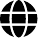}}{Website}\quad
    \resourceLink{https://huggingface.co/datasets/acruz/TextPrefBench}{\includegraphics[height=1.1em]{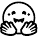}}{Benchmark}\quad
    \resourceLink{https://doi.org/10.5281/zenodo.25304576}{\includegraphics[height=1.1em]{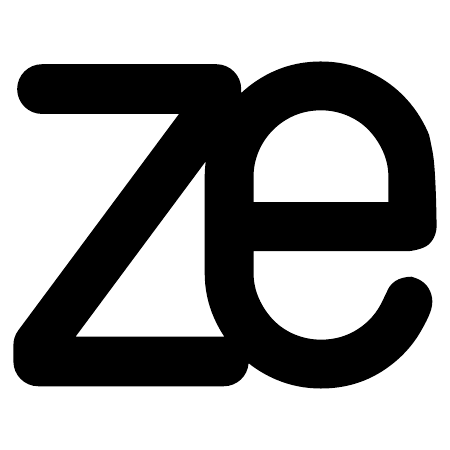}}{Artifacts}}
\fi

\lstdefinestyle{mypython}{
    language=Python,
    basicstyle=\ttfamily\small,
    keywordstyle=\color{blue}\bfseries,
    stringstyle=\color{red},
    commentstyle=\color{gray}\itshape,
    numbers=left,
    numberstyle=\tiny\color{gray},
    stepnumber=1,
    numbersep=10pt,
    backgroundcolor=\color{white},
    showspaces=false,
    showstringspaces=false,
    showtabs=false,
    frame=single,
    breaklines=true,
    breakatwhitespace=true,
    tabsize=4,
    captionpos=b
}

\ifarxiv\newcommand{\promptboxskip}{12pt plus 2pt}\fi

\newtcolorbox[auto counter, number within=section]{promptbox}[2][]{%
  colbacktitle=gray!50!black,
  coltitle=white,
  colback=gray!5,
  colframe=gray!50!black,
  boxrule=0.5pt,
  arc=4pt,
  outer arc=4pt,
  fonttitle=\bfseries,
  title={Prompt~\thetcbcounter: #2},
  before skip=\promptboxskip,
  after skip=\promptboxskip,
  enhanced,
  breakable,
  fontupper=\ttfamily\small,
  width=\linewidth,
  halign=justify,
  title filled,
  listing only,
  listing options={
    basicstyle=\ttfamily\small,
    columns=fullflexible,
    breaklines=true,
    keepspaces=true
  },
  #1
}

\newfloat{lstfloat}{htbp}{lop}
\floatname{lstfloat}{Listing}

\definecolor{greenyellow}{rgb}{0.69, 0.70, 0.29}
\definecolor{bluetick}{rgb}{0.00392157, 0.45098039, 0.69803922}
\definecolor{orangetick}{rgb}{0.87058824, 0.56078431, 0.01960784}
\definecolor{greentick}{rgb}{0.00784314, 0.61960784, 0.45098039}

\definecolor{repinteractions}{HTML}{2F8C8C}
\definecolor{reptext}{HTML}{AA4A44}
\definecolor{repcategorical}{HTML}{E08E00}

\definecolor{suggestioncolor}{rgb}{0.0,0.40,0.42}

\RequirePackage[normalem]{ulem}

\ifarxiv
  \titleformat{\subparagraph}[runin]{\normalfont\normalsize\bfseries}{}{0pt}{}[.]
  \titlespacing*{\subparagraph}{\parindent}{1.25ex plus .5ex minus .2ex}{0.6em}
\fi

\newcommand{\faded}[1]{\textcolor{gray}{#1}}

\graphicspath{{imgs/}{imgs/all-datasets_test_cf-interactions-1M/}}

\makeatletter
\let\arxiv@section\section
\let\arxiv@subsection\subsection
\newcommand{\arxivnumberheadings}{%
  \renewcommand{\section}{\@ifstar{\arxiv@section}{\arxiv@section}}%
  \renewcommand{\subsection}{\@ifstar{\arxiv@subsection}{\arxiv@subsection}}}
\newcommand{\arxivrestoreheadings}{%
  \let\section\arxiv@section
  \let\subsection\arxiv@subsection}
\makeatother

\title{A Description is Worth a Million Clicks}

\newcommand{\arxivaffil}[2]{{\small\itshape $^{#1}$#2}}
\author{%
  Andr\'{e} F. Cruz$^{1,2}$\hspace{2em}%
  Andreas Bjerre-Nielsen$^{3,4,5}$\hspace{2em}%
  Jon Kleinberg$^{6}$\hspace{2em}%
  Rediet Abebe$^{1,2,7}$\\[1ex]
  \arxivaffil{1}{Max Planck Institute for Intelligent Systems, T\"{u}bingen}\hspace{1.5em}%
  \arxivaffil{2}{T\"{u}bingen AI Center}\\
  \arxivaffil{3}{University of Copenhagen}\hspace{1.5em}%
  \arxivaffil{4}{CAISA}\hspace{1.5em}%
  \arxivaffil{5}{Statistics Denmark}\\
  \arxivaffil{6}{Cornell University}\hspace{1.5em}%
  \arxivaffil{7}{ELLIS Institute T\"{u}bingen}}
\newcommand{\arxivcorrespondence}{%
  \renewcommand{\thefootnote}{}%
  \footnotetext{Correspondence to Andr\'{e} F. Cruz: \href{mailto:andre.cruz@tuebingen.mpg.de}{\texttt{andre.cruz@tuebingen.mpg.de}}%
    \hfill\arxivresources}}
\date{December 28, 2026}

\begin{document}
\maketitle
\vspace{-0.3em}
{\arxivcorrespondence}

\begin{abstract}
Representations of human preferences guide search, content feeds, advertising,
and large language model (LLM) alignment.
For decades, these representations have been learned from fixed-form signals
(ratings, likes, clicks), and mature, scalable algorithms such as collaborative filtering were built around them.
Yet people express their preferences far more naturally in language.
LLMs now make it possible to work with such text directly.
On six large-scale datasets from Amazon and Goodreads, we compare collaborative
filtering, trained and heavily tuned on abundant interaction data, against a
zero-shot LLM prompted with item descriptions and users' past reviews.
This simple text baseline is competitive with collaborative filtering trained on around \emph{one million} interactions.
To probe why, we use LLMs to distill text into thousands of interpretable item characteristics and each user's stated preferences over them.
These features predict users' choices just as well as the text they come from.
This is consistent with Lancaster's view of goods as bundles of characteristics: a review speaks to characteristics shared by many items, whereas an interaction records a single choice.
Fixed-form and free-form representations are also complementary, jointly outperforming any single model.
\arxivonly{Together, these findings invite revisiting how preferences are elicited and encoded.}

\end{abstract}

\arxivnumberheadings
\section{Introduction}

Human preferences play a central role in many decision-making systems, from allocating public resources and matching students to schools, to recommending books, movies, and restaurants~\citep{shirali2024participatory,chen2006school,Gomez-Uribe2015}.
In all such settings, preferences are usually translated into a structured format that can be stored, compared, and optimized~\citep{arrow1951social,chevaleyre2008preference}.
While these encodings are often treated as neutral inputs, they rarely reflect how people naturally articulate their preferences~\citep{robertson2020if,shirali2024participatory}.
Instead, commonly used representations are shaped by what can be easily elicited at scale and by the algorithms available to process them~\citep{nisan2006communication,chevaleyre2008preference,duetting2011simplicity}. In practice, both pressures favor \emph{fixed-form} signals:
star ratings, binary likes, or implicit interaction traces such as clicks and views~\citep{hu2008collaborative,varian2012revealed}.
These signals are abundant and admit scalable, well-studied algorithms such as collaborative filtering~\citep{resnick1994grouplens,linden2003amazon,hu2008collaborative,koren2009matrix}.
However, fixed-form signals are intrinsically lossy:
they encode \emph{what} a user chose, but not \emph{why}~\citep{mcauley2013hidden,kleinberg2024inversion,morewedge2023human,agan2023automating}; they are biased by platform exposure~\citep{schnabel2016recommendations}; and they degrade sharply in cold-start settings,
where historical data is sparse~\citep{schein2002methods}.
More fundamentally, preferences expressed over individual items can fail to recover preferences over whole sets, such as for fairness or variety~\citep{flanigan2026internal,chevaleyre2008preference}.

By contrast, users routinely articulate preferences directly in natural language.
Unlike clicks or views, which reveal preferences only indirectly, through choices of isolated items \cite{varian2012revealed}, text lets users state what makes items valuable: attributes, trade-offs, and contextual explanations~\citep{lancaster1966new,louviere2000stated}.
Yet representation choices in ML have long been driven by what models could ingest.
Early ML researchers classified Iris flowers from petal and sepal measurements~\citep{fisher1936use}. A table of four numbers hardly described a flower better than a photograph, but models at the time could not efficiently process images.
Fixed-form interactions occupy a similar role: easy to process, but poor descriptions of what users want.
Engagement signals such as clicks and views can also diverge from users' broader goals, and engagement-optimizing systems can exploit this gap~\citep{kleinberg2022challenge,milli2025engagement}.
Text instead records what users say they want, which may track their goals more closely~\citep{milli2025engagement}.

Historically, free-form text has been difficult to operationalize at scale.
Earlier recommender systems incorporated language primarily through
bag-of-words features, topic models, or features hand-engineered by domain
experts~\citep{lops2011content,mcauley2013hidden,zhang2014explicit}.
These approaches were brittle and task-specific, limiting the generalizable preference signal that could be extracted from text.
Even after neural text models were adopted~\citep{zheng2017joint}, text-only approaches generally did not outperform well-tuned interaction-based methods~\citep{hernandez2019comparative,sachdeva2020how}.
As a result,
text was typically found most useful as an aid in
cold-start settings, and contributed little as platforms acquired more interaction data~\citep{mcauley2013hidden,sachdeva2020how}.

Recent advances in large language models (LLMs) materially change this landscape.
Modern LLMs can abstract and categorize user-authored text at scale, producing semantically meaningful representations across domains~\citep{gilardi2023chatgpt,qwen3embedding}.
Persistent ``memory'' features in LLM assistants provide a familiar example: they record users' preferences and context to personalize future responses~\citep{openai-memory}.
Mechanism design and social choice are drawing on the same capability, using LLMs to elicit preferences in natural language for course allocation and collective decision-making~\citep{soumalias2025llm,fish2024generative}.
In light of this, we revisit a longstanding preference elicitation question: when text is available, how informative is it relative to fixed-form interaction data?
Appendix~\ref{app:related_work} reviews related work in depth.

\begin{figure*}[t!]
    \centering
    \includegraphics[width=\ifarxiv\linewidth\fi,trim=0 2.5em 0 1em,clip]{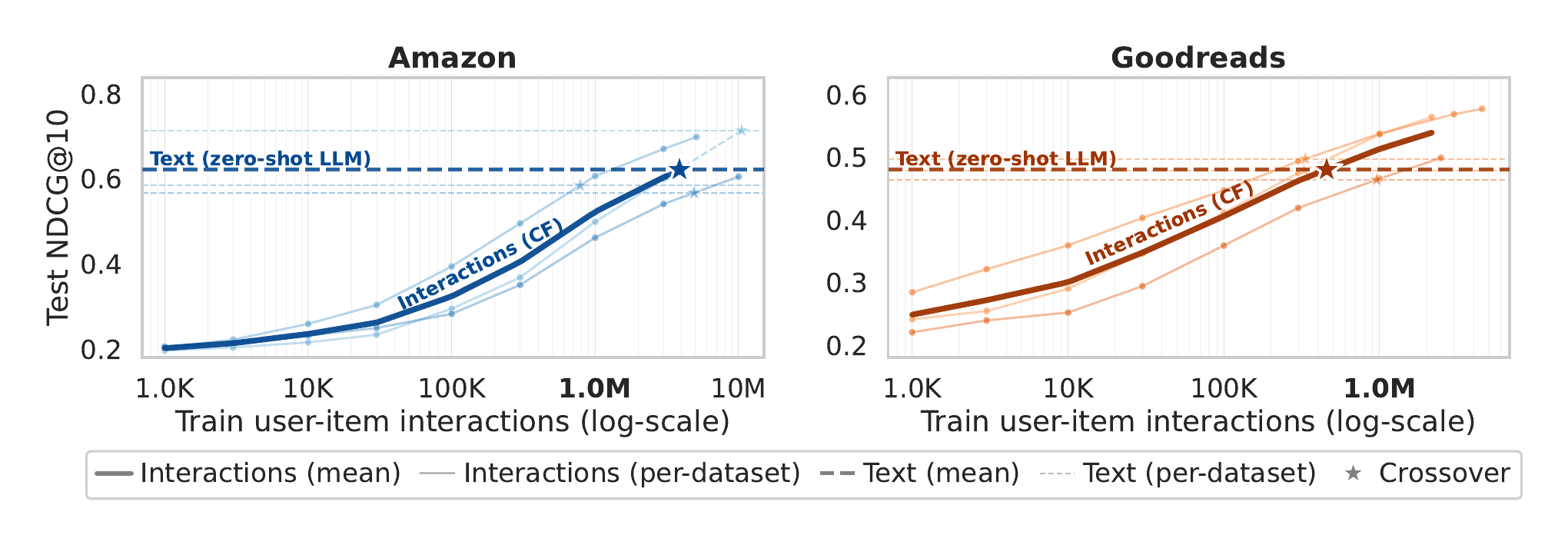}
    \caption{\textbf{Interactions-based preference model needs around $1$M training interactions to match an off-the-shelf Text-based model given a user's past reviews and item descriptions.}
    Test-set recommendation quality (NDCG@10) of matrix factorization collaborative filtering (CF) as training data grows, on Amazon and Goodreads ($3$ datasets each).
    Dashed line: Text-based zero-shot GPT-5 using user reviews.
    Thicker lines show (model, domain) averages, thin lines show per-dataset results.
    Crossover (\ding{72}) at $0.8$--$10$M on Amazon and $0.3$--$1$M on Goodreads.
    Each point: best of $154$ CF hyperparameter tuning trials by validation NDCG@10 ($8{,}316$ total).}
    \label{fig:cf-train-scaling-ndcg}
\end{figure*}

\section*{Overview}

This paper studies natural language as a first-class source of preference information.
Crucially, we acknowledge a persistent asymmetry between elicitation formats: while text is inherently more expressive, interaction data is generated passively at scale as a byproduct of system use, making it far more plentiful.
This asymmetry motivates our central question: how much task-specific training interaction data must collaborative filtering accumulate before it matches a simple, zero-shot, off-the-shelf LLM given each user's own text?
Even if only predictive performance matters, the answer bounds when a new platform can rely on language alone and when an incumbent's interaction history begins to pay off.
Beyond performance, users can freely inspect, correct, or withhold the preferences they state in language, but not those revealed through clicks in a constrained interface.
We preserve this asymmetry in all our experiments and evaluation: interaction-based models train on abundant historical data, and the off-the-shelf language models behind our text representations receive no task-specific fine-tuning.

We construct three parallel representations of user preferences from the same underlying data:
(i) user--item interaction vectors;
(ii) free-form preference descriptions distilled from user-authored reviews using an off-the-shelf LLM; and
(iii) interpretable categorical features extracted from the same reviews with an LLM (preferences over attributes rather than items).
We evaluate these representations on six large public datasets spanning two platforms: three book genres from {\tt Goodreads.com}~\citep{wan2018item} and three product categories from {\tt Amazon.com}~\citep{hou2024bridging}.

Our contributions can be summarized by three main findings:
\begin{itemize}
    \item \textbf{Free-form text is a competitive alternative to abundant interaction data.}
    Zero-shot text representations outperform interaction data (with collaborative filtering) until it reaches approximately one million training interactions (Figure~\ref{fig:cf-train-scaling-ndcg}).

    \item \textbf{LLMs distill text into item characteristics and users' stated preferences over them.}
    Scored by a small supervised model, these categorical features match the average performance of the free-form text representation.

    \item \textbf{Preference representations carry complementary signal.}
    Interaction data, free-form text, and categorical features encode distinct aspects of user preferences; simple score-averaging ensembles achieve the strongest overall performance.
\end{itemize}

\section*{\ifarxiv Experimental setup\fi}
\label{sec:experimental_setup}

This section describes the data, preference representations, and evaluation protocol behind these findings.
We structure the setup so that (i) all representations are derived from the same users, items, and observed behaviors; (ii) each is drawn from organic real-world data, which preserves naturally occurring differences in scale, coverage, and quality; and (iii) modeling choices are kept simple and standard.
Our central comparison, text versus interactions, varies the size of the collaborative-filtering training set.

\subsection*{Data}
\label{subsec:datasets}

\begin{figure*}[t!]
    \centering
    \includegraphics[width=0.95\linewidth]{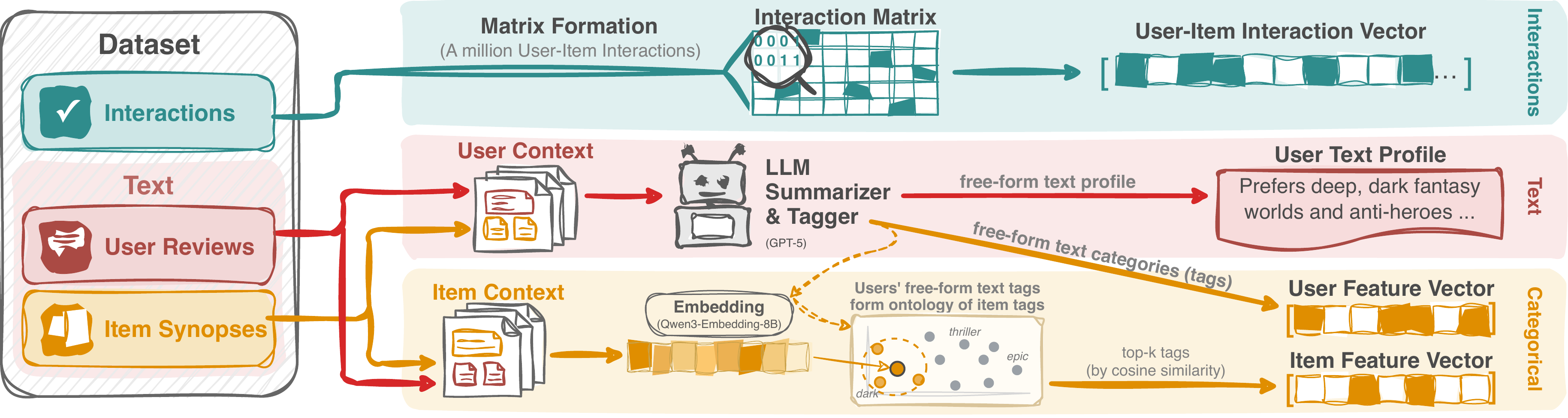}
    \caption{\textbf{Deriving three parallel preference representations from a shared dataset.}
    [\emph{Left}] Each dataset provides user--item interactions, user-authored reviews, and text descriptions of each item.
    [\emph{Top}, \textcolor{repinteractions}{\textbf{cyan}}] Interactions: a sparse binary user--item matrix $\mathbf{M}$ trains collaborative-filtering models.
    [\emph{Middle}, \textcolor{reptext}{\textbf{red}}] Text: an off-the-shelf LLM summarizes a user's past reviews and the corresponding item descriptions into a free-form text profile, which an LLM later reads to score candidate items.
    [\emph{Bottom}, \textcolor{repcategorical}{\textbf{yellow}}] Categorical: from the same user context, the LLM also emits short free-form preference tags (e.g., \textit{dark}, \textit{epic}, \textit{thriller}) with no predefined ontology; the union of users' tags defines the categorical vocabulary. Each item is placed in the same vocabulary by embedding its description and up to five reviews, and assigning its 5 nearest tags by cosine similarity. Users and items become interpretable vectors over a shared space of preference characteristics.}
    \label{fig:deriving_parallel_data}
\end{figure*}

We draw on two large-scale public collections of user reviews and interactions: {\tt Goodreads.com} book reviews~\citep{wan2018item}, and {\tt Amazon.com} product reviews~\citep{hou2024bridging}.
Both include information on each item (book or product), user--item interactions (reads or purchases), and free-form reviews written by users, which form the basis for our preference representations (Figure~\ref{fig:deriving_parallel_data}).
Goodreads is the world's largest book cataloging platform, where users track, rate, and review books they have read; an \emph{interaction} corresponds to a book that was both read and rated by a user (for consistency with Amazon, whose data include only rated purchases).
Amazon is the world's largest online retailer; an Amazon \emph{interaction} corresponds to a product that was both purchased and rated by a user.
From each platform we select three subsets (book genres, or product categories), yielding six datasets in total.
Appendix~\ref{app:datasets} details data cleaning, preprocessing, and subset statistics.

\subsection*{Preference representations}
\label{subsec:preference_representations}

Figure~\ref{fig:deriving_parallel_data} shows how we derive parallel representations from three sources of preference information: (i) user--item interactions, (ii) user-written reviews, and (iii) item descriptions.

\paragraph{Interaction matrix}
The standard interaction representation is a sparse user--item matrix $\mathbf{M}$ whose entry $M_{u,i}$ indicates whether user $u$ interacted with item $i$ (e.g., user $u$ bought and rated product $i$).
This formulation underlies a large body of recommender-system research and widespread usage in production systems
\citep{resnick1994grouplens,linden2003amazon,bennett2007netflix,hu2008collaborative}.
However, it has clear drawbacks.
A user's row in $\mathbf{M}$ is a bare log of past actions: preferences cannot be read off it directly, and the latent factors that models fit to it are opaque, so users cannot inspect or correct how the system represents them, nor choose which of their actions inform it.
The signal is also indirect: each entry records a reaction, shaped by what the platform exposed and what was popular~\citep{schnabel2016recommendations}, rather than the intent behind the choice~\citep{kleinberg2024inversion}.
Finally, $\mathbf{M}$ needs many interactions to fit well and is unreliable when they are scarce.

\paragraph{Text preference descriptions}
User-written reviews arguably provide richer and more interpretable signals than interaction logs.
For each user, we construct a ``preference context'' from their past reviews and the corresponding item descriptions.
On Goodreads, we pair each review with the book's synopsis, and include summary statistics of the user's most read authors and subgenres among the reviewed books.
On Amazon, we pair each review with the product description and include statistics for the user's most-reviewed product categories.
We use a pretrained LLM to summarize this context into a profile of the user's general preferences, limited to at most three paragraphs.
Summaries of users with many reviews tend to be more accurate and generalizable; those from sparse profiles are noisier. We treat these summaries as a standalone, human-readable representation of user preferences that can be inspected and corrected.
Appendix~\ref{app:llm_prompts} gives exact prompt templates and example profiles.

This personalized text profile mirrors the user-controllable ``memory'' features now common in LLM assistants (e.g., ChatGPT), which keep a persistent, natural-language record of user preferences, used to tailor responses to each user.
This representation has drawbacks of its own. A textual profile requires either deliberate input from the user or organic user-authored text, such as the reviews we use here.
Cost is a further drawback: unlike interaction-based models, the text representation requires LLM inference (Appendix~\ref{app:llm_querying_costs}).
The summarizing LLM may also introduce errors or biases.

\paragraph{Categorical features}
In addition to free-form text summaries, we derive a structured, categorical representation of user preferences from LLM-generated tags. For each user, the LLM produces a set of short preference descriptors (e.g., \texttt{epic-fantasy}, \texttt{female-lead}, \texttt{complex-world-building}) intended to capture salient aspects of the user's preferences. We impose no predefined ontology on these tags, so the model can surface distinctions it deems important. The union of all users' tags defines the categorical vocabulary. Across datasets, this vocabulary holds $8$K--$14$K distinct tags, and each user carries an average of $17$ (Appendix~\ref{app:tabular_details}).
Each user is then represented by a vector over this vocabulary that indicates which tags they were assigned, yielding an interpretable categorical feature representation derived from their textual reviews.

To place items in the same space, we use a text embedding model, {\tt Qwen3-Embedding-8B}~\citep{qwen3embedding}. We embed every tag in the vocabulary, embed each item's description together with up to five randomly sampled community reviews, and assign each item its $5$ nearest tags by cosine similarity (Prompt~\ref{box:tag_query_template}).
Users and items thus become feature vectors over a shared categorical space of user preferences and item attributes.
Because free-form tags can overlap semantically (e.g., {\tt fast-paced} and {\tt high-octane}), we also tested consolidating the vocabulary by clustering tag embeddings; this did not improve validation performance, so all reported results use the full vocabulary (Appendix~\ref{app:tabular_details}).

\subparagraph{Connection to Lancaster's model of consumer choice}
A classical model of consumer demand, proposed by Lancaster~\citep{lancaster1966new}, holds that people value goods for their characteristics, not the goods themselves.
How to infer and populate the characteristics space has been a long-standing empirical bottleneck: in applied work, it has typically been hand-coded, small, and chosen by the analyst~\citep{rosen1974hedonic,petrin2002quantifying}.
In Lancaster's terms, item tagging estimates the \emph{consumption technology} that maps goods to their characteristics.
We recover these characteristics from language, learning a space of roughly ten thousand characteristics.
For users, the tags record which of these characteristics each user values, as expressed in their own reviews rather than inferred from their choices.
To our knowledge, the closest work in demand estimation has focused on item-side characteristics~\citep{compiani2026demand,bajari2025hedonic,archak2011deriving}, whereas our approach infers both user and item characteristics from text.
Unlike the embeddings used in some of these studies, our named characteristics are interpretable, though only to the extent that the specific tags are meaningful.
Appendix~\ref{app:choice_model} develops this connection and outlines a conditional logit over these characteristics, which would yield interpretable taste parameters and allow testing whether tastes stated in text add information beyond those inferred from choices.

\subsection*{Models}
\label{subsec:models}

This section describes how each representation is mapped to a score that ranks items for a user.
Our text and categorical models use deliberately simple choices (e.g., zero-shot, untuned prompts) that could be improved, so our results present a lower bound on what users' text can achieve.

\paragraph{Interaction-based models}
We include two models that operate directly on user--item interaction data: collaborative filtering and a popularity baseline. An interaction is binary: for user $u$ and item $i$, it is 1 if the user has read/bought and rated the item, and 0 otherwise.
Because training-set size is our central comparison axis, we ablate the interaction-based models across training-set sizes by sub-sampling the train interactions, from small subsets up to the full 1M train interactions (Table~\ref{tab:stats_train}).
All performance results are reported on held-out interactions.

\emph{Collaborative filtering.}
We use a collaborative filtering (CF) model based on matrix factorization for implicit feedback, which remains the standard approach for modeling large-scale interaction data \citep{hu2008collaborative,rendle2020neural}. Let $\mathbf{M} \in \mathbb{R}^{n \times m}$ denote the resulting binary user--item interaction matrix. The model learns latent user and item factors, $\mathbf{U} \in \mathbb{R}^{n \times d}$ and $\mathbf{V} \in \mathbb{R}^{m \times d}$, such that $\mathbf{M} \approx \mathbf{U}\mathbf{V}^\top$. User--item affinity is the inner product $\langle \mathbf{U}_u, \mathbf{V}_i \rangle$. We implement this model using the open-source \texttt{implicit} library~\citep{frederickson2016implicit}.
At evaluation time, we \emph{fold in} each validation/test user by holding the item factors $\mathbf{V}$ fixed (learned from train interactions) and solving a regularized least-squares problem to infer that user's latent vector $\mathbf{U}_u$ from their profile interactions \citep{hu2008collaborative}. Folding-in is an evaluation-time step, distinct from the training-set-size axis, which varies how much train data the item factors $\mathbf{V}$ are learned from.

\emph{Popularity.}
The popularity baseline model ranks items by their total number of interactions in the training data. This model produces the same ranking for all users.
That is, at evaluation time, for each user, it sorts the user's 50 candidate items by relative popularity.

\paragraph{Text-based model}
Our text-based model uses only natural language inputs and zero-shot prompting of a large language model. We use GPT-5~\citep{singh2025openai} for test users' profiles, tags, and scores. To reduce cost, validation users' profiles, tags, and scores come from GPT-5-mini. Appendix~\ref{app:llm_cost_vs_performance} repeats the test pipeline on one dataset with five other LLMs. For each user--item pair, the prompt includes (i) a task description, (ii) the user's text profile (LLM-generated), (iii) the item description, and (iv) up to five top-voted community reviews of the item (from the train set).
The model is prompted to output a score from 0 to 10 representing how likely the user is to engage with the item (e.g., to buy the item on Amazon). Appendix~\ref{app:llm_prompts} gives prompt templates and scoring details.

\paragraph{Categorical model}
For categorical representations extracted from text, users and items are fixed-length feature vectors.
To score a user--item pair \((u,i)\), a small supervised model (a multilayer perceptron, MLP) maps the user's and item's categorical feature vectors to a relevance score (Appendix~\ref{app:tabular_details}).
Training has two phases: we first tune hyperparameters on a validation-only fit, then refit the best configuration for the test evaluation on all $2{,}000$ evaluation users (the profile interactions of validation and test users, plus validation users' held-out interactions). Test users' held-out interactions are naturally unused.
Hyperparameter tuning does not meaningfully improve the MLP over its default configuration: across datasets, tuning changes test NDCG@10 by at most $0.018$ (mean $+0.010$), roughly an order of magnitude less than the $+0.11$ to $+0.16$ gains that tuning brings collaborative filtering (Appendix~\ref{app:ablations}, Table~\ref{tab:default_vs_best}).

\subsection*{Evaluation}
\label{subsec:evaluation}

\begin{figure*}[t]
    \centering
    \includegraphics[trim={0 15pt 30pt 0}, clip, width=0.90\linewidth]{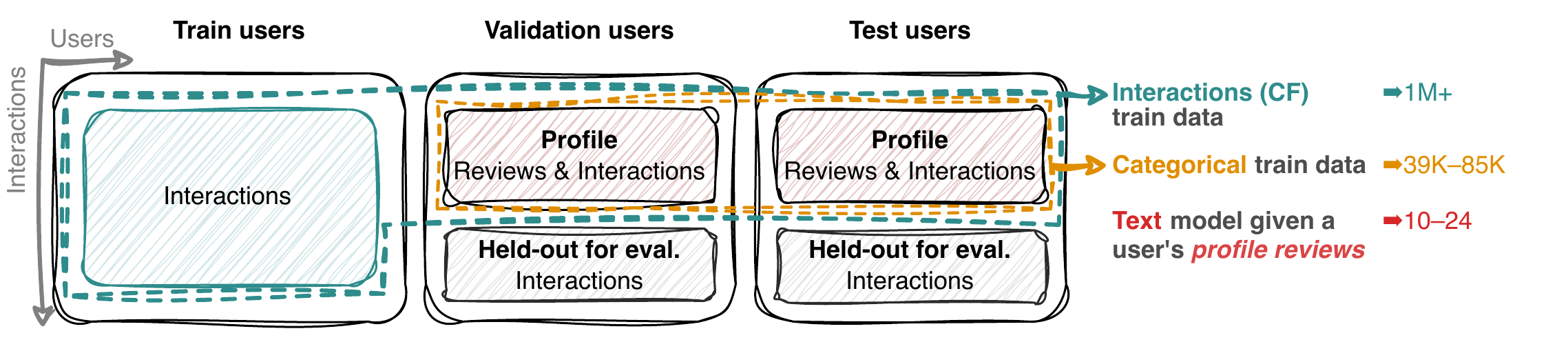}
    \caption{\textbf{The comparison is deliberately asymmetric: \textcolor{repinteractions}{Interactions (CF)} trains on $1$M+ interactions, while \textcolor{reptext}{Text} is zero-shot over a user's $10$--$24$ profile reviews.}
    We split users into \emph{train}, \emph{validation}, and \emph{test} sets (columns). Each validation and test user's interactions divide into a \emph{profile} set, which builds that user's representation, and a \emph{held-out} set of $10$ interactions for scoring.
    Interactions model (CF) trains on the full $1$M-interaction training set and folds in each evaluation user from their profile interactions to fit that user's latent factors.
    Categorical model (MLP) is fed the \texttt{<}user, item\texttt{>} categorical representations of all evaluation users' profile interactions and validation users' held-out interactions ($39$K--$85$K in total), plus randomly sampled negative examples.
    Text model builds a text profile from only the target user's profile reviews (Table~\ref{tab:stats_eval}) and the item descriptions.}
    \label{fig:eval_split}
\end{figure*}

We evaluate how well each preference representation predicts held-out interactions in a shared ranking task. Evaluation users must provide enough history to build a representation while retaining held-out interactions for testing. Figure~\ref{fig:eval_split} summarizes the split between train/validation/test users, and each user's split into profile (usable for training) and held-out (for evaluation) interactions.

\paragraph{Split in train, validation, and test} We split at the user level. Validation and test each contain $1{,}000$ users sampled uniformly from users who (i) interacted with at least 15 items and (ii) wrote at least 5 reviews. Condition (i) ensures each user has enough held-out positives; condition (ii) ensures text and categorical representations can be derived from user-authored language. All other users form the training set. Table~\ref{tab:stats_eval} reports split statistics.

\paragraph{Profile vs.\ evaluation interactions} Because models require user-specific information, we split each validation/test user's interactions into (a) a \emph{profile} set and (b) an \emph{evaluation} set.
Not every interaction carries a written review. We first sample each user's evaluation set: $10$ interactions selected at random, prioritizing interactions without a review so that review text is preserved for the profile. The profile set then consists of the remaining interactions that do have a review; these profile reviews are the only user-specific textual signal used to construct the user's text profile and categorical features.
We denote by $k$ the number of profile interactions (equivalently, the number of profile reviews) available for a user at evaluation time, its \emph{profile length}; $k$ varies across users, allowing evaluation from cold-start (small $k$) to information-rich regimes (large $k$). Profile interactions are also used by the collaborative filtering model to fit user-specific latent factors at inference time (\emph{fold in}).
All models therefore receive the same \emph{number} of inference-time interactions ($k$) for a given evaluation user, and differ only in the type of input data (text, categories, interactions vector) and how they use them (Figure~\ref{fig:eval_split}).

\paragraph{Candidate set and metric} We evaluate all models on the same candidate set for each user.
For a given evaluation user, we form 50 candidate items: $10$ held-out positives from the evaluation set and $40$ negatives sampled from items the user did not interact with, with sampling weighted by item popularity to preserve overall item-prevalence effects. Each model scores and ranks the 50 candidates.
NDCG@10 is our primary metric: all tuned models (collaborative filtering and the categorical MLP) select hyperparameters by validation NDCG@10.
Normalized discounted cumulative gain at rank 10 (NDCG@10) rewards rankings that place held-out positives near the top, with a logarithmic discount~\citep{jarvelin2002cumulated}. For a single user,
\begin{equation*}
    \mathrm{NDCG@10} = \frac{1}{Z}\sum_{j=1}^{10} \frac{\mathrm{rel}_j}{\log_2(j+1)},
\end{equation*}
where $\mathrm{rel}_j \in \{0,1\}$ indicates whether the item at rank $j$ is a held-out positive, and $Z = \sum_{j=1}^{10} 1/\log_2(j+1)$ normalizes by the ideal ranking, so NDCG@10 equals $1$ exactly when the $10$ positives fill the top $10$ ranks.
We report three further ranking-quality metrics: MRR, Recall@10, and ROC AUC. All metrics are computed per user and averaged across users.

\paragraph{Leakage and memorization}
Both platforms' data are public and predate the LLM's training, so the text model could in principle predict held-out interactions by recalling memorized data rather than by reading each user's profile.
Naturally, no prompt contains held-out interactions, and all community reviews are drawn from the training split.
Nor could the scoring model readily use memorized pretraining data: it never observes the user's own reviews or any identifier, only the three-paragraph LLM-written profile.
To do so, it would have to re-identify the user from this summary, recall their ID, recall that ID's held-out records among millions, and map the item IDs in those records back to titles.
Three experimental results argue instead for profiles that generalize.
The popularity baseline, which captures the most easily memorized signal, trails the text model by a wide margin on every dataset (Table~\ref{tab:results}).
The categorical model, whose scorer is trained only on this study's data, matches the text model's performance while reducing each user to an average of $17$ human-readable preference tags.
Finally, we also test the performance impact of outright removing every candidate item whose author, series, or title appears in the user's profile or the user's reviews; this lowers the text model's AUC by only $0.01$--$0.04$ (Table~\ref{tab:beyond_name_matching}), so the profiles do not work by simply naming specific items.
These and other generalization analyses are detailed in Appendix~\ref{app:memorization}.

\section*{Results}
\label{sec:results}

We compare three user preference representations: interaction-based collaborative filtering, text-based user profiles read by an LLM, and discrete categorical features extracted from the same text.
Table~\ref{tab:results} reports user-wise test performance for the base models across the six datasets and four ranking metrics (NDCG@10, MRR, AUC, Recall@10).
Appendix~\ref{app:additional_results} reports additional results and ablations, including comparisons across cold-start and warm-start users, cost and performance across different LLMs,
and leakage and memorization controls.

\subsection*{Text vs.\ user--item interactions}
\label{subsec:results_text_vs_cf}

\begin{figure*}[t]
    \centering
    \includegraphics[width=\linewidth,trim=1em 1em 1em 1em,clip]{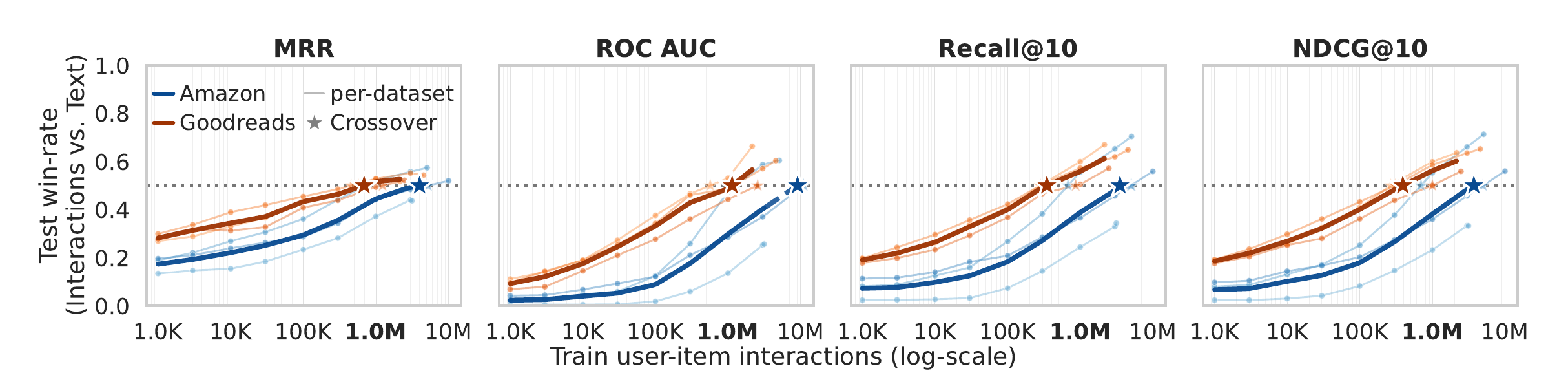}
    \caption{\textbf{Across four ranking metrics, collaborative filtering overtakes the zero-shot text model only after roughly one million training interactions.} Per-user win-rate of Interactions (CF) over Text (zero-shot GPT-5): for each panel's metric, the fraction of test users for which CF scores higher than Text, as CF's training set grows ($x$-axis, log scale). The dotted line marks parity ($50\%$ win-rate); stars mark the per-domain crossover. Thick lines are domain averages (Amazon, Goodreads); thin lines are individual datasets. Each CF point is the best of $154$ tuning trials.}
\label{fig:results_llm_vs_cf}
\end{figure*}

Figure~\ref{fig:results_llm_vs_cf} compares a text-based predictor (zero-shot GPT-5) to collaborative filtering (CF) as a function of the number of interactions CF is trained on. Across all six datasets, what users express in text provides a reliable preference signal.
For a given evaluation user, both models receive the same number of profile interactions ($k$); the only quantity varied along the $x$-axis is the number of \emph{train} interactions used to fit CF, isolating the effect of CF's training scale.
CF matches text only once trained on roughly one million interactions ($0.3$--$1$M on Goodreads, $0.8$--$10$M on Amazon), despite extensive hyperparameter tuning (Figure~\ref{fig:cf-train-scaling-ndcg}).
More training interactions yield better item factors and denser coverage of the catalog, so CF improves predictably with training scale.
By contrast, the text-based predictor is a zero-shot LLM with no task-specific training.
The crossover is not specific to GPT-5. On AZ Movies\&TV, we repeated the comparison with five other LLMs from OpenAI and Anthropic, spanning two orders of magnitude in API cost; CF matches each of them after $0.3$--$4$M training interactions, depending on the LLM and metric (Figure~\ref{fig:winrate_multi_llm}, Appendix~\ref{app:llm_cost_vs_performance}).
The crossover comes latest for the strongest text scorer, Claude Opus 5.5, at $2$--$4$M interactions, up from $0.7$--$1.3$M for GPT-5 on this dataset.

The same result holds across user regimes: text is competitive for both cold-start and warm-start users.
Appendix~\ref{app:cold_warm_results}, Figures~\ref{fig:results_cold_warm_ndcg10}--\ref{fig:results_cold_warm_rocauc}, splits test users into cold-start ($k < 10$ profile reviews) and warm-start ($k > 40$) cohorts, across all four ranking metrics.
Higher $k$ makes prediction harder, since users with longer histories tend to interact with less popular items, leading the popularity baseline to degrade sharply for data-rich users who drift toward long-tail items.
Figure~\ref{fig:book_popularity} (Appendix~\ref{app:item_popularity}) shows mean item popularity as a function of profile length $k$.
Profile length therefore has two opposing effects: longer profiles carry a stronger user-specific preference signal, while the accompanying drift toward less popular items makes the prediction task harder. On our datasets, the two roughly balance out, and model performance is stable across the cold- to warm-start range.

\subsection*{Categorical features recover interpretable characteristics}
\label{subsec:results_categorical_features}

\begin{table*}[t]
\centering
\setlength{\tabcolsep}{3pt}
\caption{Per-user test-set performance of the base preference models on six datasets from Goodreads (\emph{GR}) and Amazon (\emph{AZ}). Bold: best per (dataset, metric) and models tied with it (paired Wilcoxon test, $p > 0.05$). The Text block reports two models built from the same reviews: a zero-shot LLM scoring free-form text, and a supervised MLP over categorical features extracted from that text. The Interactions (CF) block reports four settings: $1$M or $100$K training interactions, each tuned on validation NDCG@10 or left at library defaults. Ensembles appear in Figure~\ref{fig:results_ensembles} and Table~\ref{tab:results_full}.}
\label{tab:results}
\begin{tabular}{llcccccccccccc}
\toprule
\multicolumn{2}{l}{\multirow{2}{*}{Preference representation (model)}} & \multicolumn{4}{c}{AZ Toys\&Games} & \multicolumn{4}{c}{AZ Movies\&TV} & \multicolumn{4}{c}{AZ Music} \\
\cmidrule(lr){3-6} \cmidrule(lr){7-10} \cmidrule(lr){11-14}
 & & NDCG & MRR & AUC & R@10 & NDCG & MRR & AUC & R@10 & NDCG & MRR & AUC & R@10 \\
\midrule
Text & \textit{free-form (ZS LLM)} & 0.567 & \textbf{0.818} & 0.771 & 0.522 & 0.584 & 0.822 & 0.800 & 0.540 & \textbf{0.713} & \textbf{0.922} & \textbf{0.880} & \textbf{0.662} \\
 & \textit{categorical (MLP)} & \textbf{0.595} & \textbf{0.816} & \textbf{0.803} & \textbf{0.558} & \textbf{0.679} & \textbf{0.902} & \textbf{0.871} & \textbf{0.630} & 0.699 & 0.899 & \textbf{0.885} & \textbf{0.654} \\
\addlinespace[2pt]
Interactions (CF) & \textit{1M, tuned} & 0.461 & 0.746 & 0.678 & 0.419 & 0.606 & 0.858 & 0.785 & 0.560 & 0.498 & 0.762 & 0.709 & 0.453 \\
 & \textit{1M, default} & 0.299 & 0.529 & 0.586 & 0.284 & 0.458 & 0.704 & 0.684 & 0.434 & 0.349 & 0.576 & 0.611 & 0.332 \\
 & \textit{100K, tuned} & 0.282 & 0.524 & 0.546 & 0.265 & 0.394 & 0.648 & 0.611 & 0.365 & 0.294 & 0.559 & 0.555 & 0.271 \\
 & \textit{100K, default} & 0.261 & 0.509 & 0.517 & 0.244 & 0.344 & 0.607 & 0.544 & 0.325 & 0.262 & 0.524 & 0.518 & 0.245 \\
\addlinespace[2pt]
Popularity & & 0.233 & 0.422 & 0.559 & 0.231 & 0.330 & 0.494 & 0.707 & 0.344 & 0.234 & 0.394 & 0.550 & 0.242 \\
\midrule
\multicolumn{2}{l}{\multirow{2}{*}{Preference representation (model)}} & \multicolumn{4}{c}{GR History} & \multicolumn{4}{c}{GR Fantasy} & \multicolumn{4}{c}{GR Thriller} \\
\cmidrule(lr){3-6} \cmidrule(lr){7-10} \cmidrule(lr){11-14}
 & & NDCG & MRR & AUC & R@10 & NDCG & MRR & AUC & R@10 & NDCG & MRR & AUC & R@10 \\
\midrule
Text & \textit{free-form (ZS LLM)} & 0.464 & \textbf{0.742} & 0.734 & 0.433 & 0.497 & 0.778 & 0.747 & 0.455 & 0.479 & 0.763 & 0.720 & 0.436 \\
 & \textit{categorical (MLP)} & \textbf{0.505} & \textbf{0.759} & \textbf{0.773} & \textbf{0.473} & \textbf{0.531} & 0.777 & \textbf{0.793} & \textbf{0.497} & \textbf{0.535} & \textbf{0.786} & \textbf{0.779} & \textbf{0.497} \\
\addlinespace[2pt]
Interactions (CF) & \textit{1M, tuned} & 0.466 & 0.725 & 0.708 & 0.432 & \textbf{0.538} & \textbf{0.814} & 0.741 & \textbf{0.489} & \textbf{0.536} & \textbf{0.796} & 0.735 & \textbf{0.489} \\
 & \textit{1M, default} & 0.355 & 0.612 & 0.633 & 0.332 & 0.392 & 0.673 & 0.642 & 0.353 & 0.382 & 0.654 & 0.657 & 0.348 \\
 & \textit{100K, tuned} & 0.359 & 0.613 & 0.631 & 0.337 & 0.447 & 0.731 & 0.679 & 0.405 & 0.411 & 0.682 & 0.660 & 0.374 \\
 & \textit{100K, default} & 0.304 & 0.544 & 0.586 & 0.289 & 0.376 & 0.671 & 0.619 & 0.335 & 0.331 & 0.604 & 0.603 & 0.303 \\
\addlinespace[2pt]
Popularity & & 0.180 & 0.342 & 0.497 & 0.183 & 0.236 & 0.413 & 0.541 & 0.236 & 0.206 & 0.384 & 0.489 & 0.204 \\
\bottomrule
\end{tabular}

\end{table*}

Text profiles are human-legible, but using an LLM to score each user--item pair is expensive: GPT-5 scoring costs $1.45$ USD cents per pair on average (95\% CI: $1.25$--$1.65$ cents; Appendix~\ref{app:llm_querying_costs}, Table~\ref{tab:llm_querying_costs}). Profile generation costs $4.33$ cents per user (95\% CI: $3.53$--$5.13$ cents), but it runs once per user rather than once per candidate item, so scoring accounts for over $90\%$ of the total cost. Scoring is quickly getting cheaper: with GPT-6-luna, a recent, smaller, and more efficient model, it costs $0.02$ cents per pair on AZ Movies\&TV and total API cost falls by $98\%$, while zero-shot AUC and NDCG@10 drop by only $0.02$ (Appendix~\ref{app:llm_cost_vs_performance}). Categorical features derived from the same text provide a more efficient alternative, while remaining interpretable.
To test whether text's predictive signal can be recovered in a structured, interpretable form, we derive discrete categorical features from the same user-authored reviews.
A small supervised MLP then maps the user and item categorical feature vectors to a relevance score; we fit it on 39K--85K interactions per dataset, light supervision relative to the 1M interactions used to train collaborative filtering.
The MLP is itself not interpretable, but each user's and item's representation is.
Where full end-to-end interpretability is required, the MLP can be replaced by a simpler scoring rule over the same features, at the cost of some performance.

Figure~\ref{fig:results_llm_vs_tabular} (Appendix~\ref{app:cold_warm_results}) compares the categorical model to the text-based LLM across profile lengths.
Across datasets and user cohorts, the categorical model roughly matches the text-based LLM. The model also rivals or outperforms collaborative filtering, which infers the same users' tastes from their choices by training on more than an order of magnitude more interactions (Table~\ref{tab:results}).
Both the text and categorical models draw on the same reviews, but the LLM reads the full text profile and the categorical model sees only the explicit tags.
Their similar performance does not necessarily imply that the LLM relies on such categories internally, but it does show that recurring, human-interpretable categories can capture the predictive signal in free-form text.
Neither model dominates and each scores higher on some (dataset, metric) pairs (Table~\ref{tab:results}).
The categorical model matches the LLM despite a much coarser representation of the same reviews, likely because it is trained on task-specific data while the LLM predicts zero-shot.
This suggests headroom in the text representation itself: a scorer trained on the same data could extract more from the full profiles than zero-shot scoring does.
Stronger LLMs mainly benefit the zero-shot scorer: across six LLMs on AZ Movies\&TV, the LLM scorer NDCG@10 varies by $0.13$, against only $0.02$ for the categorical model built on the same LLM's tags (Appendix~\ref{app:llm_cost_vs_performance}).

The categorical model's training data include the test users' own profile interactions, which collaborative filtering also uses to fit each test user's latent factors.
Fit on the $1{,}000$ validation users alone, the MLP loses $0.06$--$0.07$ NDCG@10 on Amazon and $0.10$--$0.17$ on Goodreads, and falls below the text model on five of six datasets (Appendix~\ref{app:no_test_user_training}).
Its match with the text model therefore holds for a model fit on the available profile interactions, as a deployed model could be.
The larger Goodreads loss is consistent with sparse tag coverage: more than half of Goodreads test users' tag occurrences involve tags that no validation user carries, against about a third on Amazon.
We tested this by grouping tags into $100$ clusters, all of which occur among validation users, so every test tag maps to a feature seen in training.
This shrinks the Goodreads loss to $0.04$--$0.06$, close to Amazon's $0.02$--$0.05$ under the same clustering, which supports the coverage explanation (Table~\ref{tab:categorical_robustness_k100}).

\subsection*{Complementary preference signals}
\label{subsec:results_complementary_signals}

\begin{figure}[ht!]
    \centering
    \ifarxiv
    \includegraphics[width=\linewidth]{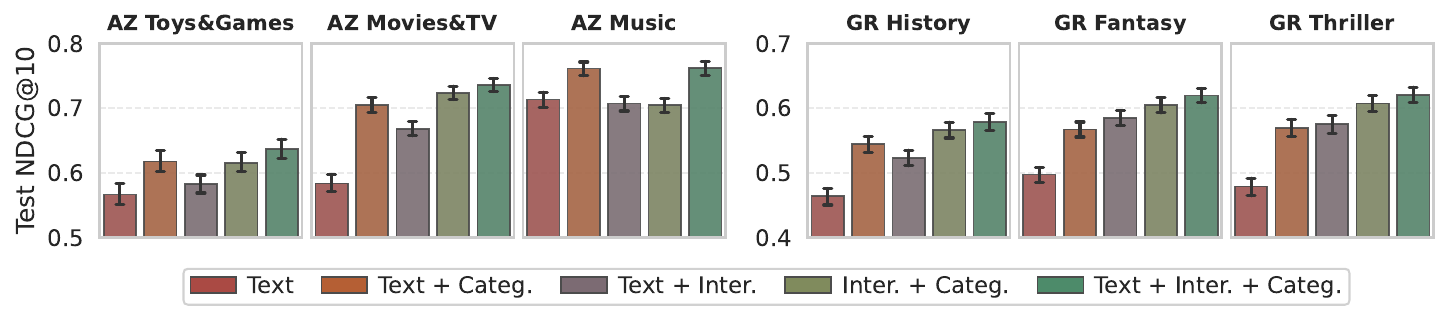}
    \fi
    \caption{\textbf{The three-way ensemble is best or tied-for-best on every dataset.} Test NDCG@10 of the text model and four ensembles, averaged over test users; error bars are $95\%$ bootstrap confidence intervals.
    MRR, AUC, and Recall@10 show the same pattern (Table~\ref{tab:results_full}).}
\label{fig:results_ensembles}
\end{figure}

Having shown that text and categorical representations each carry strong signal, we test whether they capture complementary information.
We construct simple ensembles by averaging relevance scores across user representations.
Figure~\ref{fig:results_ensembles} shows the pairwise and three-way ensembles at NDCG@10; Table~\ref{tab:results_full} compares base models and ensembles on all four metrics.

Ensembling text-based and categorical representations yields consistent performance gains, despite both being derived from the same underlying input data, namely users' written reviews, indicating that each preserves distinct aspects of the preference signal.
We observe similar improvements when ensembling text-based and interaction-based models, suggesting that free-form text and fixed-form interactions complement each other.

Finally, the three-way ensemble combining text, categorical, and interaction representations achieves the best or statistically tied-for-best result (paired Wilcoxon test~\citep{wilcoxon1945individual}, $p > 0.05$) in every (dataset, metric) cell (shown for NDCG@10 in Figure~\ref{fig:results_ensembles} and for all four metrics in Table~\ref{tab:results_full}).
These results indicate that free-form text, categorical tags, and interaction data encode overlapping but non-redundant preference signals that can be effectively combined with simple ensembling.

\section*{Discussion and conclusion}
\label{sec:discussion_conclusion}

This paper asks how much historical interaction data is needed to match the preference signal in a user's own words.
We find that collaborative filtering needs on the order of a million train interactions to match the off-the-shelf GPT-5 model given only a few paragraphs about a user and textual descriptions of candidate items.
To examine the underlying mechanism, we automatically extract thousands of interpretable item characteristics from users' review text, and map users' stated preferences and item representations onto this shared space of characteristics.
We find that these features predict users' choices as well as the text they come from.
Finally, we show that all three representations of user preferences encode complementary information. Together, free-form text, categorical features, and interaction data yield the best performance on all six datasets.

Our results suggest that free-form text can stand in for large amounts of interaction data, well beyond the cold-start settings where it was traditionally found most useful.
In economic prediction tasks, a pretrained LLM has been found to substitute for only hundreds of domain-specific observations~\citep{gao2026how}, far fewer than the million interactions it matches here.
This contrast suggests that preferences in plain language are an unusually information-rich signal.

\paragraph{Scope and limitations}
Our comparison preserves real-world advantages of interaction-based methods:
collaborative filtering benefits from abundant task-specific data and is heavily tuned.
The LLM, in contrast, is used zero-shot and receives no task-specific data.
In addition, our evaluation setup itself arguably favors interaction-based methods.
As is standard in recommender-system benchmarks, we score models on predicting held-out interactions, the very objective collaborative filtering is trained on.
This objective is easy to evaluate, but it likely diverges from broader measures of user satisfaction and well-being~\citep{milli2025engagement}.
Taken together, these factors suggest that our results are a conservative estimate of what text-based preference representations can achieve,
with considerable room for improvement through specialized and more capable LLMs.

At the same time, our evaluation is scoped to six datasets from two online platforms, Amazon and Goodreads, and is restricted to users who authored reviews.
Text is likely most informative where it can fully describe the item, such as books, and less so where experiences vary from one visit to the next, such as restaurants or hotels.
Both corpora are public and drawn from popular, heavily reviewed domains, so the LLM's general knowledge of these domains and their items likely contributes to its zero-shot performance.
How the LLM fares on items released after the pre-training cut-off date remains to be seen.
Still, the categorical model, whose scorer is trained only on this study's data, matches the text model's performance while reducing each user to an average of $17$ human-readable preference tags drawn from their reviews.
This suggests that much of the predictive signal lies in general characteristics of what users like, rather than in knowledge of specific items.

\paragraph{Costs and risks of text}
Using LLMs at scale is expensive: the LLM is called once per user to build the text profile, and again for every candidate item.
However, it is quickly getting cheaper: switching from GPT-5 to GPT-6-luna cut API costs by $98\%$ with little loss in performance.
The categorical representation sidesteps most of this cost by using the LLM only to build each user's profile.
Together, cheaper GPT-6-luna profiles and categorical scoring cut the API cost of evaluating $1{,}000$ users from $\$675$ to $\$1$.
Beyond cost, text brings risks of its own.
LLMs can infer private attributes of a text's author~\citep{staab2024beyond}, so stored text profiles raise privacy concerns, as interaction logs also do~\citep{kosinski2013private}.
An LLM scorer also reads item descriptions and reviews written by others.
Sellers could hide instructions in this text to inflate their items' scores~\citep{greshake2023not}.

\paragraph{Choice models and mechanism design}
Our comparison also relates to the economics of demand estimation.
Collaborative filtering represents users and items through latent factors inferred from choices, whereas the categorical representation places them in a shared space of named characteristics.
Both share the structure of Lancaster's classic model of consumer choice~\citep{lancaster1966new,mcfadden1974conditional}, in which people value goods for their characteristics rather than the goods themselves.
Characteristics are thus a natural unit of preference: they extend to goods no one has chosen yet, and they match how people describe what they want.
In the estimation of choice models, a long-standing empirical challenge has been obtaining measures of the characteristics themselves, which have typically been hand-coded and low-dimensional, with each consumer's tastes over them inferred from repeated choices.
In our framework, language supplies both, characteristics from item descriptions and tastes from users' own reviews, enabling a scalable alternative (Appendix~\ref{app:choice_model}).

Any elicitation interface is itself a mechanism (a set of rules mapping what people report to what they receive), and users respond to those rules when deciding what to report.
Two classic design requirements follow.
Users are more likely to share preference text if doing so improves their experience (a participation constraint), and will state their preferences honestly only if doing so works in their favor (incentive compatibility).
Both are plausible for recommendation systems, where stated preferences and the goal of recommending items that users value are broadly aligned.
The user statements that we study also sidestep a core concern about stated preferences, hypothetical bias \cite{louviere2000stated}, because they are reviews written after consumption.
These constraints play a bigger role in the allocation of scarce goods, where reported preferences determine who gets what and misreporting can pay.
Our static evaluation leaves open how richer preference representations interact with such strategic behavior.
Whether a language interface elicits preferences without shaping them is a further open question.

\paragraph{Broader impact}
These findings invite revisiting how recommendation, allocation, and assignment systems elicit and encode preferences.
The choice of representation shapes what systems optimize: engagement is easy to measure and optimize from logged interactions, so engagement-maximizing feeds follow naturally from machinery built on fixed-form signals.
Such feeds can exploit the gap between users' in-the-moment behavior and their considered preferences~\citep{kleinberg2022challenge,kleinberg2024inversion}.
Preferences stated in a user's own words plausibly sit closer to considered judgment than behavioral traces do, and our results show that LLMs make them competitive with abundant interaction data.

Stated preferences are also legible.
Persistent ``memory'' features in LLM assistants provide a useful design precedent: the user's profile is a plain-language record that its owner can read, correct, and delete, whereas a learned model offers only opaque latent factors.
Such a profile could travel across platforms, and its owner could choose which actions inform it.
Future preference-learning systems could provide similar control while retaining interactions as a complementary signal.
Text may ease participatory design, in which stakeholders help set a system's objectives~\citep{shirali2024participatory}, since fixed-form encodings rarely reflect how people naturally articulate their preferences~\citep{robertson2020if}.

A text-first approach to representing user preferences can benefit both users and platforms, with improved transparency and improved predictive performance.
This approach could be a first step away from the opaque, engagement-maximizing feeds that now shape much of what people see online, giving agency back to users.
Our results support a simple design principle: ask users what they want, and let them answer in their own words.

\arxivrestoreheadings

\subsubsection*{Acknowledgments}

The authors are grateful to Yatong Chen and Ricardo Dominguez-Olmedo for many discussions that shaped this work and for their feedback at every stage. We are grateful to Moritz Hardt, Ariel Procaccia, and Ana-Andreea Stoica for invaluable discussions that shaped the framing of this work, and to Jerry Green and Matthew Rabin for key economic insights.

We thank the International Max Planck Research School for Intelligent Systems (IMPRS-IS) for supporting Andr\'e F. Cruz. Rediet Abebe thanks the Hector Foundation and the Andrew Carnegie Fellowship Program for supporting this work. We thank grants from the Simons Foundation and MacArthur Foundation for supporting Jon Kleinberg. This work was partially completed during research visit at the Harvard John A. Paulson School of Engineering and Applied Sciences.

We wrote the initial experiment and data-processing code ourselves, and used Claude code (Opus 4.6 to 5.5 and Fable 5 to 5.2) to help extend the data-pipeline to the Amazon corpus, and most of the final plotting code.
We also used Claude as an editing aid, to review drafts and suggest improvements to organization and wording. The authors reviewed all AI-assisted outputs and take full responsibility for the work.

\bibliography{shared/refs}

\clearpage
\appendix
\begin{center}
  {\LARGE\bfseries Appendix\par}
\end{center}
\vspace{0.5em}
\counterwithin{figure}{section}
\counterwithin{table}{section}
\let\arxivappsection\section
\renewcommand{\section}{\FloatBarrier\arxivappsection}
\makeatletter
\let\arxiv@origtable\table
\renewcommand{\table}[1][tbp]{%
  \def\arxiv@place{#1}\def\arxiv@H{H}%
  \ifx\arxiv@place\arxiv@H\def\arxiv@place{htbp}\fi
  \edef\arxiv@next{\noexpand\arxiv@origtable[\arxiv@place]}\arxiv@next}
\makeatother
\section{Related work}
\label{app:related_work}

We draw on three lines of work.
The first studies how preferences are elicited and represented, the limitations imposed by constrained (fixed-form) elicitation, and recent efforts in mechanism design to elicit and use natural-language preferences using LLMs.
The second examines the use of text as a signal in recommender systems, from early bag-of-words-style representations to recent LLM-based approaches.
The third studies the alignment of LLMs with human preferences, where the feedback format and heterogeneity of annotators have become central considerations.
We review each and highlight the empirical gap our work addresses.

\paragraph{Preference elicitation and representation}
There has long been a trade-off between expressiveness and usability in preference elicitation.
In mechanism design and social choice, the chosen preference language (for example, rankings, cardinal utilities, or restricted reports) is itself a design decision that determines which welfare-relevant trade-offs can be communicated and optimized.
Chevaleyre et al.~\citep{chevaleyre2008preference} survey representations in combinatorial domains.
D{\"u}tting et al.~\citep{duetting2011simplicity} study the trade-off formally.

Consider a reader who likes political thrillers only when they are not graphic.
A like or dislike for a particular thriller gives us no way to record the qualification.
In combinatorial models~\citep{chevaleyre2008preference} such dependencies between attributes (``I prefer slower-paced books unless they are part of a long series'') are natural.
The range of answers an interface allows, or even the ones it invites, can systematically bias the reports~\citep{robertson2020if}.

The same limitations creep up when training modern foundation models.
Reward models used in training typically rely on thumbs-up/down judgments or rankings of candidate answers.
Finer feedback can improve reward learning~\citep{wu2023fine}, but it's difficult to elicit and model reliably~\citep{collins2024beyond}.

Flanigan and Si~\citep{flanigan2026internal} model individuals as weighing multiple internal priorities.
In their model, insisting on a choice confounds indifference with a conflict between priorities.
They show that local pairwise comparisons provably cannot recover preferences concerning the outcome as a whole (e.g., fairness or egalitarian concerns).
The authors propose eliciting priorities directly through text and structured queries.
Our own results shine light on how much preference signal users' text carries in practice.

Even when individual preferences are transitive, no aggregation rule can simultaneously satisfy a set of seemingly minimal desiderata~\citep{arrow1951social}.
Consider the Condorcet paradox~\citep{condorcet1785}.
Three individuals rank $A$, $B$ and $C$ as follows.
\[
\succ_1:\; A \succ B \succ C,\quad
\succ_2:\; B \succ C \succ A,\quad
\succ_3:\; C \succ A \succ B.
\]
Voters 1 and 3 prefer $A$ to $B$. $B$ beats $C$ and $C$ beats $A$ by the same margin.
Pairwise majority rule thus gives $A \succ B \succ C \succ A$ despite individual transitivity.
This well-known result shows how restricted reports such as rankings can omit information relevant to aggregation and normative objectives~\citep{procaccia2006distortion}.

A related distinction is between revealed and stated preferences.
The users' interactions with a platform are typically treated as revealed preferences, as they are entangled with exposure and the constrained user interface over which interactions are recorded.
Revealed preferences are thus a biased view of the user's true preferences \citep{kleinberg2022challenge,agan2023automating}.
On the other hand, preferences stated in free-form text are unconstrained.
Language-based profiles can be seen as a form of stated preference that also conveys explanations and nuance invisible in platform interaction logs~\citep{robertson2020if}.
Related work by Li et al.~\citep{li2025eliciting} shows that when an LLM asks users free-form questions, the resulting preference specifications are more informative than user-written prompts or labeled examples.

\paragraph{Natural-language elicitation in mechanism design and social choice}
In the combinatorial assignment mechanism of Soumalias et al.~\citep{soumalias2025llm}, a student writes down their course preferences just once, and an LLM later answers comparison queries on the student's behalf.
Huang et al.~\citep{huang2025accelerated} use similar proxies to speed up bidder elicitation in combinatorial auctions.
In social choice, Fish et al.~\citep{fish2024generative} use LLMs to aggregate free-text opinions into proportionally representative slates of statements.
Whether natural-language reports suffice for allocation and aggregation has so far been tested in small pilots or with simulated participants.
With product reviews, in our setting, we can measure the preference signal at scale, benchmarked against abundant interaction data platforms already collect.
On the related question of incentives, see the extensions of peer prediction~\citep{lu2024eliciting} and proper scoring rules~\citep{wu2024elicitationgpt} to textual reports scored by LLMs.

\paragraph{Textual preference signals in recommender systems}
Text has been used in recommender systems for decades.
Early NLP pipelines typically reduced language to tabular signals, such as bag-of-words representations with terms weighted by classic schemes such as TF--IDF~\citep{salton1988term,lops2011content}.
Later work sought to learn latent representations of text.
Wang and Blei~\citep{wang2011collaborative} combined topic modeling with matrix factorization to recommend scientific articles.
Their model inferred topics from article titles and abstracts and refined each article's representation based on which readers saved it to their libraries.

A similar approach proved useful for learning from user-authored reviews.
McAuley and Leskovec~\citep{mcauley2013hidden} linked the topics discussed in reviews to the latent factors underlying star ratings.
They combined both preference inputs by jointly minimizing the rating prediction error and the negative log-likelihood of the review text (under a bag-of-words topic model).
Zhang et al.~\citep{zhang2014explicit} made some of these dimensions explicit, using reviews to infer which product characteristics users cared about and how well each product performed along those dimensions.
Subsequent work used neural networks to learn representations of both users and items directly from reviews~\citep{zheng2017joint}.
Nevertheless, the gains over simpler collaborative filtering methods were often modest, and text was typically used as side information to supplement sparse interaction histories~\citep{mcauley2013hidden,sachdeva2020how}.

Recent advances in language modeling materially change text's role.
LLMs allow direct interpretation of unstructured user-authored text, without task-specific fine-tuning or feature engineering.
In controlled evaluations, Sanner et al.~\citep{sanner2023large} find LLMs competitive near cold start when given preference descriptions explicitly elicited from users.
Zheng et al.~\citep{zheng2024harnessing} demonstrate that fine-tuned LLMs can effectively leverage text-rich signals in sequential recommendation.
Close to our comparison, existing work finds that GPT-2 prompted with movie titles is competitive with matrix factorization only when the latter is trained on fewer than 100 users \cite{sileo2022zero}.
More recently, Ryu et al.~\citep{ryu2025enhancing} reported that off-the-shelf LLMs reading a user's reviews could predict user's ratings as well as standard matrix factorization trained on a few thousand ratings.

These comparisons unequivocally demonstrate text can encode dense preference information.
However, existing studies ignore key operational realities, including training on limited interaction data, using default hyperparameters for collaborative filtering baselines, or relying on text purposefully elicited for recommendations in a lab setting.
It remains unclear how informative organically occurring text is relative to interaction data at scale.

\paragraph{Alignment and preference heterogeneity}
Standard methods for LLM alignment learn preferences from fixed-form feedback, typically pairwise judgments pooled across annotators~\citep{christiano2017deep,ouyang2022training}.
First, pairwise comparisons limit what each person can express about their preferences~\citep{flanigan2026internal}.
Evidence suggests that learning from both language and comparison feedback outperforms learning from either alone \citep{chen2024learning}.
Second, pooling treats the population's preferences as homogeneous.
When preferences differ, direct alignment can optimize a Borda-style aggregate rather than the population-average reward. Recovering the latter requires annotator-linked information \citep{shirali2025direct}.
Axiomatic analyses likewise show that standard reward learning violates basic social-choice desiderata \citep{ge2024axioms}, and Conitzer et al.~\citep{conitzer2024social} argue that social choice theory should guide how such diverse feedback is aggregated.
LLMs can help aggregate preferences by synthesizing representative positions from free-text opinions \citep{fish2024generative}. Groups with conflicting views can also use LLMs to draft consensus statements \citep{tessler2024ai}.
Other approaches personalize alignment by representing multiple values or conditioning model behavior on individual users \citep{sorensen2024roadmap}. Datasets such as PRISM preserve annotator profiles alongside their feedback for this purpose \citep{kirk2024prism}.
Closest to our work, Nam et al.~\citep{nam2025learning} summarize each user's preferences and conversation history into text that conditions a personalized reward model.
We find that users' own reviews are informative about their individual preferences.
Our ensembles of text and interaction signals achieve the strongest overall performance, mirroring the complementarity of language and comparison feedback in alignment \citep{chen2024learning}.

\paragraph{Interpretable representations of text preference data}
Can textual feedback be compressed into structured representations without losing its preference signal?
Several papers on LLM alignment study this question by extracting structured, interpretable representations of free-form feedback that can be inspected and audited.
Movva et al.~\citep{movva2025whats} find that preference datasets often admit low-dimensional, human-interpretable representations in which a small number of latent or structured features capture much of the signal used by dense reward models.
Findeis et al.~\citep{findeis2025inverse} frame alignment as a compression problem. They distill large collections of pairwise judgments into concise natural-language principles or constitutions that reconstruct preferences and surface systematic biases.
Grounding these principles in the reasons people give for their preferences yields constitutions that study participants preferred \citep{bell2026learning}.
Other work decomposes preferences into sociolinguistic or multi-attribute dimensions.
Related work in recommendation builds editable natural-language user profiles to improve transparency and scrutability \citep{ramos2024transparent,zhou2024language}.
We investigate whether extracting categorical features with LLMs preserves the preference signal in large datasets of user reviews.

\paragraph{Gap and contribution}
Existing work establishes that text can encode meaningful preference information beyond fixed-form structured data. Evidence from both recommender systems~\citep{sanner2023large,ramos2024transparent} and LLM alignment~\citep{movva2025whats,findeis2025inverse} shows that explicitly elicited preference text can support rich, and often interpretable, representations.
Most of these results come from controlled settings with clean, purpose-collected text. They leave open how informative users' own reviews are compared with the abundant historical interaction data available to platforms.
We provide the first head-to-head comparison with modern LLMs of free-form preference text and structured preference representations under realistic conditions, using benchmark datasets drawn from real-world platforms. We show that a zero-shot text predictor remains competitive until collaborative filtering is trained on roughly one million interactions, and that much of text's signal can be distilled into interpretable, LLM-extracted categorical features.

\section{The choice-model connection}
\label{app:choice_model}

\subsection{The Lancaster--McFadden framework for preferences over characteristics}
\label{app:cm_framework}

A classical model of consumer demand, proposed by Lancaster~\citep{lancaster1966new}, holds that people value goods for their characteristics, not the goods themselves. A central difficulty has been measuring those characteristics; our method provides a new way of supplying them from language. For example, a book can be desirable not because it is a particular book but because it has certain features or qualities  (e.g., being fast-paced or having rich world-building). In our pipeline these qualities are recovered as tags read from what users write. Consumers thus prefer some qualities and characteristics over others, and value goods according to their characteristics.

The framework has two components. The first is what Lancaster refers to as a \emph{consumption technology}, which maps goods to the characteristics they possess. Readers of books may disagree about whether they \emph{want} a fast-paced book, but the framework treats whether a book \emph{is} fast-paced as a property of the book. A key assumption here is that everyone perceives the characteristics the same way, i.e., all consumers face the same technology. In reality, some characteristics are close to objective, such as whether a book belongs to a specific series, while others are contested. This assumption is standard in the literature. In our context, it means that goods carry a shared characteristics set, inferred by an imperfect model that induces some error. \S\ref{app:cm_logit} discusses the implications. The second component is how each consumer attaches weights to those characteristics, where taste enters and consumers differ.

Because preferences attach to characteristics of the goods, and not the goods themselves, the framework enables predictions even for items that have never been chosen or observed. A new good may simply be a bundle of familiar characteristics. An unseen good therefore gets predictions close to those of familiar goods with similar characteristics. In this way, the original framework of Lancaster anticipated what recommender systems now call cold-start.

McFadden~\citep{mcfadden1974conditional} supplied a tractable random-utility framework for estimating discrete choice over observed characteristics. Specifically, adding an idiosyncratic shock to characteristics-based utility, with the shock following a type-I extreme value distribution, yields the conditional logit model. When this model is applied to choice data it identifies the weights on characteristics.\footnote{The discrete-choice version also avoids the divisibility and corner-solution problems of Lancaster's linear formulation.} This framework has been used to empirically value new goods introduced into a market from the attributes they combine, such as the CT scanner~\citep{trajtenberg1989welfare} and the minivan~\citep{petrin2002quantifying}.

How to infer and populate the characteristics space has been a long-standing empirical bottleneck. In applied work it has typically been hand-coded, small, and chosen by the analyst~\citep{rosen1974hedonic,petrin2002quantifying}, and the gap between the attributes an econometrician records and those a consumer perceives is why demand models must leave room for characteristics they cannot see~\citep{berry1995automobile}. Recovering those hidden characteristics has itself become a line of research~\citep{bajari2005demand}. Our approach offers a scalable way to infer characteristics space of goods from text.
We recover them from language, learning a space of roughly ten thousand characteristics that is large, interpretable, and predictive.
In Lancaster's terms, our item-tagging step estimates the consumption technology that maps from goods to characteristics that his framework takes as given and that the analyst has otherwise supplied by hand.
Clustering this space into fewer characteristics (\S\ref{app:ablations}) further eases interpretability, at a modest cost to the categorical model (around $0.03$ validation NDCG@10 with $1{,}000$ clusters and $0.06$ with $100$).

\subsection{Collaborative filtering as a latent-characteristics model}
\label{app:cm_cf_as_rum}

The models we compare all assign utility in an interplay between a user-level vector and item-side vector, but differ vastly in how they get computed and their meaning.
The categorical MLP first computes the element-wise product $x_{ut}x_{it}$, the overlap between the user's vocabulary and the item's, tag by tag. These overlaps along with the absolute difference, $|x_{ut}-x_{it}|$, are inputs to a neural network that computes the relevance score. Collaborative filtering works quite differently, but  shares the same interaction between user-side and item-side representations. Its score is the inner product $\langle \mathbf{U}_u, \mathbf{V}_i\rangle = \sum_d U_{ud}V_{id}$, the same overlap-and-weight operation over dimensions that are neither named nor chosen. The conditional logit is arguably the simplest model using the same interplay. It replaces the neural network structure of the MLP with simple set of weights of the characteristics, one taste coefficient $\beta_t$ per characteristic. This simplicity also makes the conditional logit more interpretable. We outline this model in \S\ref{app:cm_logit}.

In economics, an inner-product score becomes a multinomial logit once model weights are estimated by maximizing a softmax likelihood over a choice set \citep{mcfadden1974conditional}. For matrix factorization, the alternative attributes are the latent item factors, $\mathbf{V}_i$, and the coefficient vector, $\mathbf{U}_u$, holds the user's preferences over them. Latent-factor choice models of this kind have been used for restaurant choice and grocery purchases~\citep{athey2018estimating,ruiz2020shopper}.

We do not train collaborative filtering as a conditional logit and want to highlight some differences. We use the standard implicit-feedback estimator~\citep{hu2008collaborative}. This approach minimizes a confidence-weighted squared error over the full user-item matrix instead of a likelihood. Observed user-item pairs get assigned the weight $1+\alpha$ and every unobserved pair is assigned unit weight. The negatives are not drawn during training, because every item the user has not interacted with enters the scoring as a weak negative.
Here, the confidence weight $\alpha$ thus plays a similar role to the positive-to-negative weighting stemming from sampling negative alternatives.
Thus, the model optimizes over the full user-item matrix rather than sampled alternatives, using an unnormalized loss rather than a choice probability. Sampled negatives enter our design only in the evaluation candidate sets and in fitting the categorical scorer. Finally, the scoring uses squared error on a binary target, so the estimator is closer to a linear probability model over latent characteristics than to a logit.

On the user side, collaborative filtering also infers the users' taste parameters from behavior. This is done by running a regularized regression of profile interactions on item factors that are held fixed. For the categorical representation there is an analogous user-side representation, $\mathbf{x}_u$, that comes from an LLM reading what the user wrote. The users profile interactions enter the categorical model only as training pairs for the shared MLP weights. For both models, the inputs serve as user-side taste vectors, one inferred from choices and one extracted from the text.

From this perspective, the collaborative filtering and categorical models are two distinct ways of constructing representations of users and items. One uses latent characteristics inferred from behavior while the other uses named characteristics measured from language. What we contribute is not a new framework for choice modeling but an approach for inferring interpretable characteristics rather than latent ones. These characteristics can be applied in existing discrete choice frameworks.

\subsection{Related approaches for text and embeddings in demand estimation}
\label{app:cm_related}

The use of text as data is already established in economics~\citep{gentzkow2019text}. The applications to demand estimation have primarily used text and unstructured data to describe the goods.

Compiani et al.~\citep{compiani2026demand} extract embeddings from product descriptions and images. These embeddings are used as product characteristics in a mixed logit, recovering substitution patterns that hand-coded attributes can miss. Bajari et al.~\citep{bajari2025hedonic} extract attributes from text and images with neural networks to estimate hedonic price indices on Amazon apparel. Earlier, Archak et al.~\citep{archak2011deriving} mined product features and consumer opinions from reviews and estimated the pricing power of individual features from sales-rank data. The three studies differ in method and in target, but they all use text as a source of item characteristics; the consumer enters only through their choices.

Our setting has text on both sides. Item characteristics come from descriptions and community reviews, as in the work above; user characteristics come from that user's own writing, expressed in the same vocabulary. To our knowledge, the closest work in demand estimation has focused on item-side characteristics whereas our approach infers both user and item characteristics from text.

Our approach also differs in how text is represented. Unlike the embeddings used in the studies above, our named characteristics make coefficients interpretable, though only to the extent that the specific tags are meaningful. The extraction process is therefore crucial, since a coefficient means something only if the characteristic is measured correctly~\citep{ludwig2026large}, an issue we return to in \S\ref{app:cm_logit}.

\subsection{A Lancaster-style conditional logit}
\label{app:cm_logit}

Because the categorical representation places users and items in the same space of named characteristics, a conditional logit can be fitted directly on it, with one coefficient per characteristic. Write the utility user $u$ derives from item $i$ as
\begin{equation}\label{eq:choice}
u_{ui} = \gamma^\top \mathbf{x}_i + \beta^\top(\mathbf{x}_u \odot \mathbf{x}_i) + \varepsilon_{ui},
\end{equation}
where $\gamma_t$ is the average marginal utility from characteristic $t$ and $\beta_t$ the additional utility when the user's own text also carries tag $t$. Personalization is then a pure interaction effect. Econometrically this is a conditional logit with observed heterogeneity, where the user's tags play the role that sociodemographics play in McFadden's original applications, except that they are extracted from the user's own prose instead of using, e.g., recorded age or income.

To interpret the categorical representation within a random utility framework, we treat each observed interaction as arising from a latent choice occasion. The feasible choice set is approximated by the full available collection of items, including items that were not yet available at the time of the interaction. This constructed choice set may not capture consumers' actual consideration sets, and should be interpreted rather as a probabilistic approximation.

Our general utility function in \Eqref{eq:choice} nests a simpler baseline model with no role for the user's stated preferences over tags. If we set $\beta = 0$ the model becomes an item-side only logit that captures average tastes over characteristics. Running a statistical test of $\beta = 0$ therefore asks whether stated preferences carry information beyond average tastes over characteristics. That restricted model is also what would remain for a user who has written nothing (a cold start).

The characteristics are measured variables from LLMs. In prediction the goal is ranking items accurately, and interpretation is secondary. Conversely, for the conditional logit researchers are likely to be primarily interested in interpreting the coefficients and doing inference on them. Thus, measurement error in the tags a user likes, $\mathbf{x}_u$, and item tags, $\mathbf{x}_i$, can propagate into the estimated coefficients $\hat{\gamma}$ and $\hat{\beta}$. Interpreting these coefficients therefore requires several checks. First, a validation sample of human-checked user--tag pairs is needed~\citep{ludwig2026large}. Second, the estimates should be shown to be robust to rewording the extraction prompt and to changing the extraction model.

We do not estimate the model in this paper. Estimating the model involves a number of modeling choices that we leave for future work.\footnote{A non-exhaustive list of problems to be dealt with includes: sampling of non-chosen alternatives and restricting these to items available at the time of the choice; applying the correction that popularity-weighted sampling requires~\citep{mcfadden1978modelling}; estimating on distinct clusters of the tag space where each coefficient has a name; fitting on training users so that no parameter is fit on a user the model is later scored on.} This framework for modeling choice and integrating characteristics from text is intended as an interpretable probabilistic representation of the recommendation task and not as a fully structural demand model.

\section{Datasets}
\label{app:datasets}

Our six datasets cover three book genres from {\tt Goodreads.com}~\citep{wan2018item} and three product categories from {\tt Amazon.com}~\citep{hou2024bridging}.
We report each dataset's filtering rules, user splits and sample sizes.
We also compare item popularity across profile lengths.

\subsection{Data preprocessing and filtering}

We apply a set of conservative filtering steps to improve data quality and to ensure a consistent interpretation of what a user-item interaction is.
On both Goodreads and Amazon corpora, the number of records need not equal the number of books/items a user read/purchased.
Any field in a record can be missing, including the read indicator, start and completion dates, star rating and free-form review.
On both platforms, we keep only records with a positive read indicator (or ``purchased'' on Amazon data) and a non-null rating.
To exclude incomplete or implausibly short reading events, we also require a start date and a completion date at least one calendar day later.
Only reviews of at least 500 characters enter the user's profile.
Unless otherwise noted, model fitting, interaction statistics and experiments use this filtered sample.

\subsection{Goodreads genres and Amazon product categories}

On the Goodreads corpus, experiments are conducted separately on three genre-specific subsets: \textit{``Fantasy \& Paranormal''}, \textit{``Mystery, Thriller \& Crime''}, and \textit{``History \& Biography''}.
On the Amazon corpus, experiments are conducted separately on the following product categories: \textit{``Digital Music''}, \textit{``Movies \& TV''}, and \textit{``Toys \& Games''}.
Tables~\ref{tab:stats_train} and~\ref{tab:stats_eval} report split statistics for all six subsets.

\subsection{Statistics by representation}
\label{app:representation_stats}

We derive all three representations from the same filtered interactions.
CF uses user--item pairs, the supervised MLP uses categorical tags, and the zero-shot LLM reads text.
Tables~\ref{tab:stats_train} and~\ref{tab:stats_train_degree} give the respective training samples for CF and the MLP.
Table~\ref{tab:stats_eval} describes evaluation users' profiles and scoring tasks, and Table~\ref{tab:stats_tabular} the tag vocabulary (\S\ref{app:tabular_details}).
For CF we focus on training samples of $1$K to $1$M interactions (Table~\ref{tab:stats_train}); the full sweep goes up to $10$M (Table~\ref{tab:hparams_cf}). The main comparisons use $1$M.
The supervised MLP instead trains on the evaluation population itself, as the evaluation users have the necessary text data to generate categorical tags.
It is fit on the \emph{profile} interactions of the $1{,}000$ validation and $1{,}000$ test users, plus validation users' held-out interactions ($39$K--$85$K interactions in total per dataset, Table~\ref{tab:stats_train_degree}).
We exclude test users' held-out interactions from model fitting and profile construction.
Each profile interaction has a review of at least $500$ characters. We build each user's text profile from these reviews (Table~\ref{tab:stats_eval}).
These profile reviews run longer on Goodreads than on Amazon (median $190$--$250$ versus $142$--$185$ words on test users).
For each user with a profile, all three models score the same $50$ candidates, a mix of $10$ held-out positives ($20\%$) and $40$ popularity-weighted negatives.
Only the evaluation scripts see the labels for the task being scored.
The API's content filter blocked profile generation for $1$--$15$ test users per dataset after flagging parts of their reviews as violating the provider's usage policies.
Without profiles, these users have no text or categorical representation, so the text and categorical results cover the remaining $985$--$999$ test users per dataset.

\begin{table}[tb]
\centering
\small
\setlength{\tabcolsep}{4pt}
\caption{\textbf{Collaborative-filtering training-set sizes.}
Counts of distinct users and items in the CF training matrix at each sample size. See Table~\ref{tab:stats_train_degree} for the MLP. The text model requires no task-specific training.
Training sets accumulate whole users in random order until the target interaction count is met, overshooting it by at most $2.5\%$ ($1$K), $1.2\%$ ($10$K), $0.4\%$ ($100$K), and $0.01\%$ ($1$M) across datasets.
The full eligible pool (gray) is shown for reference. The main comparisons use capped samples.}
\label{tab:stats_train}
\begin{tabular}{lrrrrrrrrrrr}
\toprule
& \multicolumn{8}{c}{\textbf{Train-set size (interactions)}} & \\
\cmidrule(lr){2-9}
& \multicolumn{2}{c}{\textbf{1K}}
& \multicolumn{2}{c}{\textbf{10K}}
& \multicolumn{2}{c}{\textbf{100K}}
& \multicolumn{2}{c}{\textbf{1M}}
& \multicolumn{3}{c}{\faded{\textbf{Full pool}}} \\
\cmidrule(lr){2-3} \cmidrule(lr){4-5} \cmidrule(lr){6-7} \cmidrule(lr){8-9} \cmidrule(lr){10-12}
\textbf{Dataset}
& Users & Items & Users & Items & Users & Items & Users & Items
& \faded{Users} & \faded{Items} & \faded{Interactions} \\
\midrule
GR Fantasy   & 110 & 867 & 730 & 5.3K & 7.4K & 27.0K & 74.2K & 94.2K & \faded{337.7K} & \faded{155.7K} & \faded{4.55M} \\
GR Thriller  & 117 & 847 & 1.0K & 6.6K & 11.7K & 30.5K & 116.8K & 97.2K & \faded{275.6K} & \faded{127.9K} & \faded{2.35M} \\
GR History   & 129 & 876 & 1.3K & 6.3K & 13.0K & 33.1K & 129.6K & 117.5K & \faded{321.6K} & \faded{163.2K} & \faded{2.47M} \\
\midrule
AZ Music         & 348 & 985 & 4.1K & 9.1K & 43.3K & 63.3K & 431.7K & 302.3K & \faded{1.35M} & \faded{571.2K} & \faded{3.14M} \\
AZ Movies\&TV  & 428 & 978 & 4.3K & 8.5K & 40.9K & 49.8K & 417.7K & 169.4K & \faded{2.13M} & \faded{317.5K} & \faded{5.08M} \\
AZ Toys\&Games & 534 & 1.0K & 5.3K & 8.8K & 53.6K & 58.4K & 542.3K & 242.6K & \faded{6.71M} & \faded{686.1K} & \faded{12.33M} \\
\bottomrule
\end{tabular}
\end{table}

\begin{table}[tb]
\centering
\small
\setlength{\tabcolsep}{6pt}
\caption{\textbf{Per-user and per-item degree, and supervised-MLP training data.}
For collaborative filtering, interaction degree (mean / median) at the $1$M size used in the main comparisons; for the categorical MLP, the training set spans the $2{,}000$ evaluation users ($1{,}000$ validation $+$ $1{,}000$ test), as described in \S\ref{app:representation_stats}. ``Int./user'' is the per-user count of these positive training interactions (mean / median over the combined population) and ``Total int.'' their sum.
On Amazon the median training user contributes just one interaction at every sample size. The heavy tails put the means well above the medians.}
\label{tab:stats_train_degree}
\begin{tabular}{lcc cc}
\toprule
& \multicolumn{2}{c}{\textbf{Interactions (CF), at 1M}} & \multicolumn{2}{c}{\textbf{Categorical (MLP)}} \\
\cmidrule(lr){2-3} \cmidrule(lr){4-5}
\textbf{Dataset} & Int./user & Int./item & Int./user & Total int. \\
                 & (mean / med.) & (mean / med.) & (mean / med.) & \\
\midrule
GR Fantasy   & 13.5 / 4 & 10.6 / 2 & 42.5 / 27 & 85.0K \\
GR Thriller  & 8.6 / 3  & 10.3 / 2 & 36.7 / 22 & 73.5K \\
GR History   & 7.7 / 3  & 8.5 / 2  & 33.1 / 22 & 66.3K \\
\midrule
AZ Music         & 2.3 / 1 & 3.3 / 1 & 31.8 / 20 & 63.7K \\
AZ Movies\&TV  & 2.4 / 1 & 5.9 / 2 & 30.3 / 19 & 60.7K \\
AZ Toys\&Games & 1.8 / 1 & 4.1 / 1 & 19.6 / 17 & 39.3K \\
\bottomrule
\end{tabular}
\end{table}

\begin{table}[tb]
\centering
\small
\setlength{\tabcolsep}{5pt}
\caption{\textbf{Evaluation-user profiles.} Per-user counts and lengths of the profile reviews that build each held-out evaluation user's representation, for test and validation users separately; each profile cell reports mean / median.
A review of at least $500$ characters puts an interaction in the \emph{profile} (``Profile int.\ $\equiv$ reviews'').
All other interactions go into the held-out pool, which must contain at least $10$.
The zero-shot LLM uses the full profile.
Training users' reviews enter scoring prompts only as community reviews (\S\ref{app:llm_prompts}).
``Held-out eval'' comprises $10$ positives sampled at random from the pool with a fixed seed (pos$^{+}$) and $40$ popularity-weighted negatives (neg$^{-}$) per user.}
\label{tab:stats_eval}
\begin{tabular}{lccc ccc c}
\toprule
& \multicolumn{3}{c}{\textbf{Test users}}
& \multicolumn{3}{c}{\textbf{Validation users}}
& \multirow{2}{*}{\shortstack{\textbf{Held-out eval}\\(pos$^{+}$/neg$^{-}$)}} \\
\cmidrule(lr){2-4} \cmidrule(lr){5-7}
\textbf{Dataset}
& \shortstack{Profile int./user\\($\equiv$ reviews)} & Review words & Review chars
& \shortstack{Profile int./user\\($\equiv$ reviews)} & Review words & Review chars
& \\
\midrule
GR Fantasy   & 23.6 / 12 & 316 / 250 & 1754 / 1370 & 21.7 / 12 & 318 / 240 & 1772 / 1329 & $10^{+}/40^{-}$ \\
GR Thriller  & 19.5 / 10 & 249 / 190 & 1399 / 1055 & 19.4 / 11 & 260 / 203 & 1461 / 1131 & $10^{+}/40^{-}$ \\
GR History   & 17.0 / 10 & 271 / 196 & 1543 / 1110 & 20.2 / 11 & 283 / 209 & 1617 / 1191 & $10^{+}/40^{-}$ \\
\midrule
AZ Music         & 19.9 / 10 & 261 / 185 & 1518 / 1058 & 21.8 / 11 & 244 / 178 & 1411 / 1011 & $10^{+}/40^{-}$ \\
AZ Movies\&TV  & 17.2 / 10 & 247 / 171 & 1422 / 966  & 19.4 / 9  & 244 / 169 & 1403 / 943  & $10^{+}/40^{-}$ \\
AZ Toys\&Games & 10.3 / 7  & 186 / 142 & 1010 / 759  & 10.5 / 7  & 185 / 144 & 1001 / 770  & $10^{+}/40^{-}$ \\
\bottomrule
\end{tabular}
\end{table}

\subsection{Predictive power of items' popularity}
\label{app:item_popularity}

\begin{figure}[h!]
    \centering
    \includegraphics[width=\linewidth]{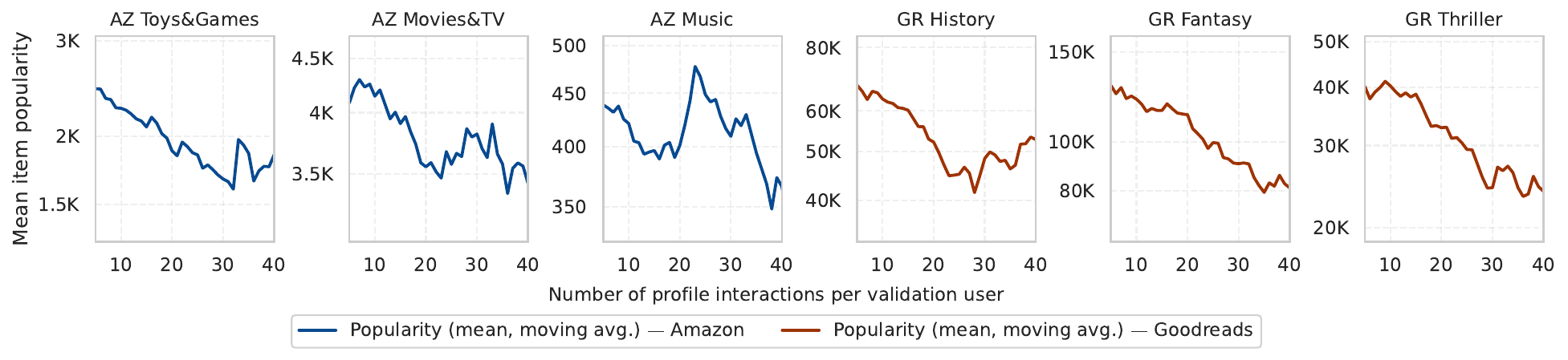}
    \caption{\textbf{[All six datasets, Validation]} Mean popularity of the items users interacted positively with, as a function of each user's profile length (number of profile interactions), shown up to 40 profile interactions (covering 87--97\% of validation users, depending on the dataset).
    Computed using a sliding window of $\pm 10$ profile interactions.
    Item popularity is measured as the total number of ratings an item has received on the platform; note the per-panel log scale.}
    \label{fig:book_popularity}
\end{figure}

Users with longer histories tend to choose less popular items on average (Figure~\ref{fig:book_popularity}).
This may explain why ranking by popularity loses ground rapidly for longer profiles.

\section{Categorical feature extraction details}
\label{app:tabular_details}

For each user we ask an LLM for free-form preference tags based on the reviews in their profile. We embed the tags with {\tt Qwen3-Embedding-8B}~\citep{qwen3embedding} and optionally cluster them by cosine similarity. Model selection on validation NDCG@10 retains the unclustered full tag vocabulary on all six datasets (clustering never improves on it; \S\ref{app:ablations}). Items are embedded into the same space and assigned their $5$ nearest tags by cosine similarity. We fit a small supervised MLP on the training interactions described in \S\ref{app:representation_stats} ($39$K--$85$K positive interactions per dataset; Table~\ref{tab:stats_train_degree}). It maps the element-wise product and absolute difference of the user's and item's categorical feature vectors, $\mathbf{x}_u$ and $\mathbf{x}_i$, i.e., $[\,\mathbf{x}_u \odot \mathbf{x}_i\,;\,|\mathbf{x}_u - \mathbf{x}_i|\,]$, to a relevance score.
For each positive pair we sample $5$, $10$, $20$, or $50$ negatives, depending on the selected configuration.
Sampling is popularity-weighted and gives roughly $300$K--$2.0$M negative pairs per final binary MLP fit.
Table~\ref{tab:stats_tabular} counts distinct tags over the validation and test users scored by the final model.
The LLM generates $8$K--$14$K such tags per dataset.
Each unclustered tag defines one feature in both the user and item vectors.
A user has only $15$--$17$ of these tags on average.

\begin{table}[tb]
\centering
\small
\setlength{\tabcolsep}{5pt}
\caption{\textbf{Categorical feature vocabulary.} LLM-generated tag vocabulary, over the merged validation+test population scored by the selected model; the model's training-set size is reported in Table~\ref{tab:stats_train_degree}.
Validation NDCG@10 selects the unclustered full vocabulary on all six datasets, so the feature dimension equals the number of distinct user tags; users span $\approx 15$--$17$ tags.}
\label{tab:stats_tabular}
\begin{tabular}{lcccc}
\toprule
\textbf{Dataset} & \shortstack{Tag\\clusters} & \shortstack{Distinct\\user tags} & \shortstack{Tags\\/user}
                 & \shortstack{Distinct\\item tags} \\
\midrule
GR Fantasy   & Full & 14.1K & 17.3 & 3.83K \\
GR Thriller  & Full & 12.8K & 16.7 & 2.80K \\
GR History   & Full & 14.3K & 16.5 & 4.42K \\
\midrule
AZ Music         & Full & 9.74K & 17.3 & 5.75K \\
AZ Movies\&TV  & Full & 7.93K & 15.4 & 4.50K \\
AZ Toys\&Games & Full & 8.67K & 16.4 & 4.71K \\
\bottomrule
\end{tabular}
\end{table}

\FloatBarrier
\section{Additional results and ablations}
\label{app:additional_results}

Results in \S\ref{app:additional_results_plusplus}, \S\ref{app:cold_warm_results}, \S\ref{app:no_test_user_training}, \S\ref{app:llm_querying_costs}, \S\ref{app:llm_cost_vs_performance}, and \S\ref{app:memorization} correspond to test data.
For the hyperparameter searches in \S\ref{app:ablations} we used the validation data to select one configuration per method for the main comparisons.

\subsection{Full model comparison}
\label{app:additional_results_plusplus}

Table~\ref{tab:results_full} complements Table~\ref{tab:results} in the main text, reporting all base models and all ensemble combinations across the six datasets and four ranking metrics (NDCG@10, MRR, AUC, Recall@10).

\begin{table*}[h!]
\centering
\setlength{\tabcolsep}{3pt}
\caption{User-wise test-set performance of base models and their ensembles on Goodreads (\emph{GR}) and Amazon (\emph{AZ}), across four ranking metrics (NDCG@10, MRR, AUC, Recall@10). Best overall in bold, best base model underlined; paired-Wilcoxon ties ($p > 0.05$) share the marker. The Interactions (CF) block reports four settings: 1M or 100K training interactions, each with hyperparameters tuned on validation NDCG@10 (as for the categorical MLP) or left at library defaults.}
\label{tab:results_full}
\begin{tabular}{llcccccccccccc}
\toprule
\multicolumn{2}{l}{\multirow{2}{*}{Preference representation (model)}} & \multicolumn{4}{c}{AZ Toys\&Games} & \multicolumn{4}{c}{AZ Movies\&TV} & \multicolumn{4}{c}{AZ Music} \\
\cmidrule(lr){3-6} \cmidrule(lr){7-10} \cmidrule(lr){11-14}
 & & NDCG & MRR & AUC & R@10 & NDCG & MRR & AUC & R@10 & NDCG & MRR & AUC & R@10 \\
\midrule
\multicolumn{2}{l}{Text + Interactions + Categorical} & \textbf{0.637} & \textbf{0.874} & \textbf{0.823} & \textbf{0.590} & \textbf{0.735} & \textbf{0.934} & \textbf{0.897} & \textbf{0.683} & \textbf{0.762} & \textbf{0.930} & \textbf{0.917} & \textbf{0.721} \\
\multicolumn{2}{l}{Interactions + Categorical} & 0.616 & 0.847 & 0.810 & 0.575 & 0.723 & 0.915 & 0.893 & \textbf{0.678} & 0.705 & 0.877 & 0.892 & 0.673 \\
\multicolumn{2}{l}{Text + Categorical} & 0.618 & 0.843 & 0.816 & 0.577 & 0.705 & 0.921 & 0.882 & 0.654 & \textbf{0.761} & \textbf{0.942} & 0.914 & 0.714 \\
\multicolumn{2}{l}{Text + Interactions} & 0.583 & 0.838 & 0.790 & 0.535 & 0.668 & 0.911 & 0.848 & 0.610 & 0.707 & 0.894 & 0.887 & 0.667 \\
\midrule
Text (LLM) & & 0.567 & \underline{0.818} & 0.771 & 0.522 & 0.584 & 0.822 & 0.800 & 0.540 & \underline{0.713} & \underline{0.922} & \underline{0.880} & \underline{0.662} \\
Categorical \textit{from Text} (MLP) & & \underline{0.595} & \underline{0.816} & \underline{0.803} & \underline{0.558} & \underline{0.679} & \underline{0.902} & \underline{0.871} & \underline{0.630} & 0.699 & 0.899 & \underline{0.885} & \underline{0.654} \\
\addlinespace[2pt]
Interactions (CF) & \textit{1M, tuned} & 0.461 & 0.746 & 0.678 & 0.419 & 0.606 & 0.858 & 0.785 & 0.560 & 0.498 & 0.762 & 0.709 & 0.453 \\
 & \textit{1M, default} & 0.299 & 0.529 & 0.586 & 0.284 & 0.458 & 0.704 & 0.684 & 0.434 & 0.349 & 0.576 & 0.611 & 0.332 \\
 & \textit{100K, tuned} & 0.282 & 0.524 & 0.546 & 0.265 & 0.394 & 0.648 & 0.611 & 0.365 & 0.294 & 0.559 & 0.555 & 0.271 \\
 & \textit{100K, default} & 0.261 & 0.509 & 0.517 & 0.244 & 0.344 & 0.607 & 0.544 & 0.325 & 0.262 & 0.524 & 0.518 & 0.245 \\
\addlinespace[2pt]
Popularity & & 0.233 & 0.422 & 0.559 & 0.231 & 0.330 & 0.494 & 0.707 & 0.344 & 0.234 & 0.394 & 0.550 & 0.242 \\
\midrule
\multicolumn{2}{l}{\multirow{2}{*}{Preference representation (model)}} & \multicolumn{4}{c}{GR History} & \multicolumn{4}{c}{GR Fantasy} & \multicolumn{4}{c}{GR Thriller} \\
\cmidrule(lr){3-6} \cmidrule(lr){7-10} \cmidrule(lr){11-14}
 & & NDCG & MRR & AUC & R@10 & NDCG & MRR & AUC & R@10 & NDCG & MRR & AUC & R@10 \\
\midrule
\multicolumn{2}{l}{Text + Interactions + Categorical} & \textbf{0.579} & \textbf{0.837} & \textbf{0.808} & \textbf{0.532} & \textbf{0.619} & \textbf{0.872} & \textbf{0.834} & \textbf{0.570} & \textbf{0.620} & \textbf{0.874} & \textbf{0.820} & \textbf{0.569} \\
\multicolumn{2}{l}{Interactions + Categorical} & 0.566 & 0.819 & 0.795 & 0.521 & 0.605 & 0.859 & 0.822 & 0.557 & 0.607 & 0.859 & 0.809 & 0.557 \\
\multicolumn{2}{l}{Text + Categorical} & 0.544 & 0.815 & 0.792 & 0.502 & 0.567 & 0.824 & 0.813 & 0.525 & 0.570 & 0.821 & 0.796 & 0.526 \\
\multicolumn{2}{l}{Text + Interactions} & 0.523 & 0.774 & 0.773 & 0.487 & 0.585 & \textbf{0.862} & 0.797 & 0.531 & 0.575 & 0.840 & 0.781 & 0.524 \\
\midrule
Text (LLM) & & 0.464 & \underline{0.742} & 0.734 & 0.433 & 0.497 & 0.778 & 0.747 & 0.455 & 0.479 & 0.763 & 0.720 & 0.436 \\
Categorical \textit{from Text} (MLP) & & \underline{0.505} & \underline{0.759} & \underline{0.773} & \underline{0.473} & \underline{0.531} & 0.777 & \underline{0.793} & \underline{0.497} & \underline{0.535} & \underline{0.786} & \underline{0.779} & \underline{0.497} \\
\addlinespace[2pt]
Interactions (CF) & \textit{1M, tuned} & 0.466 & 0.725 & 0.708 & 0.432 & \underline{0.538} & \underline{0.814} & 0.741 & \underline{0.489} & \underline{0.536} & \underline{0.796} & 0.735 & \underline{0.489} \\
 & \textit{1M, default} & 0.355 & 0.612 & 0.633 & 0.332 & 0.392 & 0.673 & 0.642 & 0.353 & 0.382 & 0.654 & 0.657 & 0.348 \\
 & \textit{100K, tuned} & 0.359 & 0.613 & 0.631 & 0.337 & 0.447 & 0.731 & 0.679 & 0.405 & 0.411 & 0.682 & 0.660 & 0.374 \\
 & \textit{100K, default} & 0.304 & 0.544 & 0.586 & 0.289 & 0.376 & 0.671 & 0.619 & 0.335 & 0.331 & 0.604 & 0.603 & 0.303 \\
\addlinespace[2pt]
Popularity & & 0.180 & 0.342 & 0.497 & 0.183 & 0.236 & 0.413 & 0.541 & 0.236 & 0.206 & 0.384 & 0.489 & 0.204 \\
\bottomrule
\end{tabular}

\end{table*}

The best base model varies by dataset. The three-way ensemble is unbeaten, being best or statistically tied for best on every dataset and metric (see also Figure~\ref{fig:results_ensembles}).

\subsection{Cold-start vs.\ warm-start users}
\label{app:cold_warm_results}

\begin{figure}[h!]
    \centering
    \includegraphics[width=\linewidth]{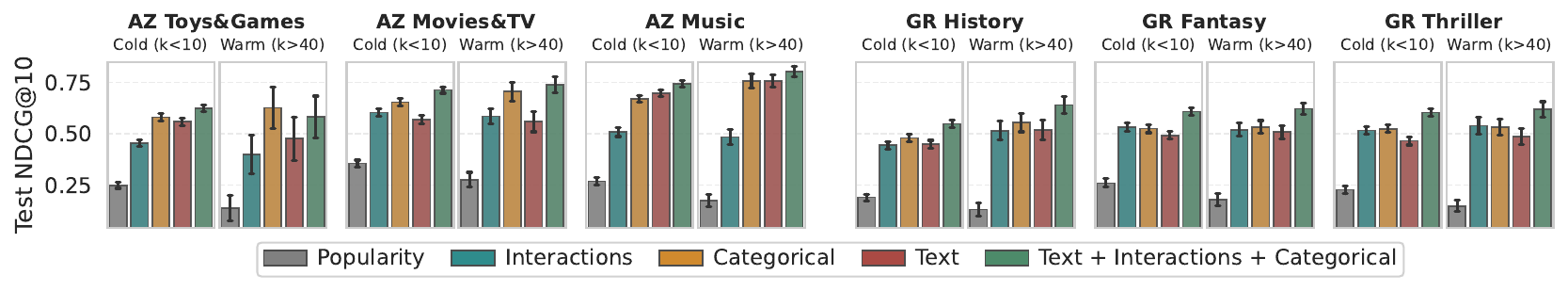}
    \caption{\textbf{[Test]} NDCG@10 of the four base models and the three-way ensemble for cold-start ($k < 10$ profile reviews) and warm-start ($k > 40$) users.
    Bars show user means with bootstrapped $95\%$ confidence intervals.
    Collaborative filtering (Interactions) is trained on at most $1$M interactions.}
    \label{fig:results_cold_warm_ndcg10}
\end{figure}

\begin{figure}[h!]
    \centering
    \includegraphics[width=\linewidth]{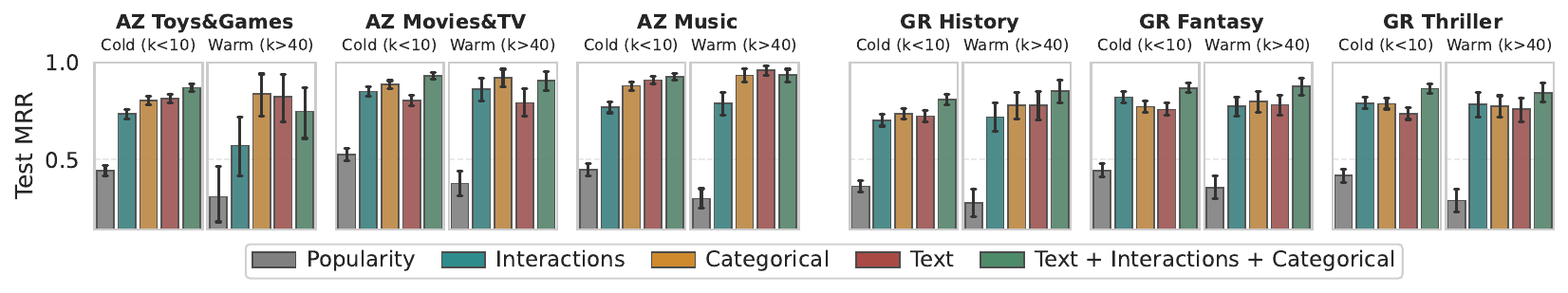}
    \caption{\textbf{[Test]} MRR for cold-start ($k < 10$) and warm-start ($k > 40$) users, as in Figure~\ref{fig:results_cold_warm_ndcg10}.}
    \label{fig:results_cold_warm_mrr}
\end{figure}

\begin{figure}[h!]
    \centering
    \includegraphics[width=\linewidth]{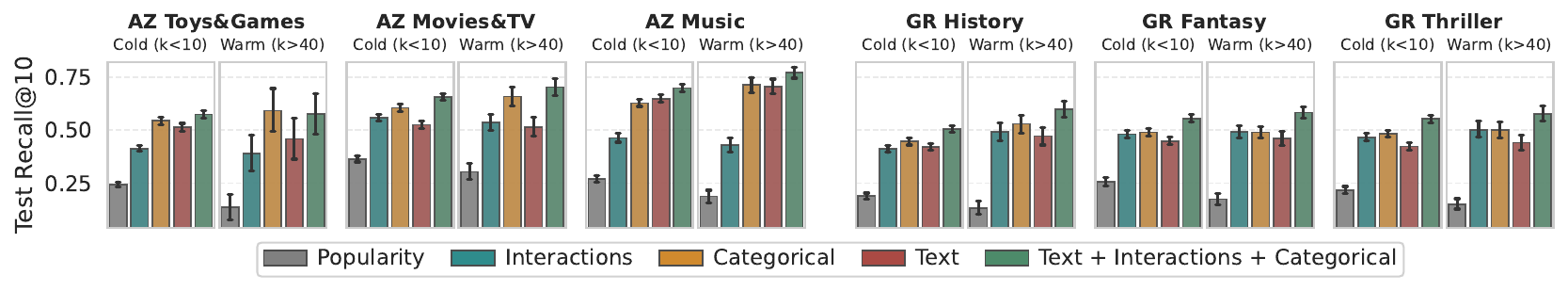}
    \caption{\textbf{[Test]} Recall@10 for cold-start ($k < 10$) and warm-start ($k > 40$) users, as in Figure~\ref{fig:results_cold_warm_ndcg10}.}
    \label{fig:results_cold_warm_recall10}
\end{figure}

\begin{figure}[h!]
    \centering
    \includegraphics[width=\linewidth]{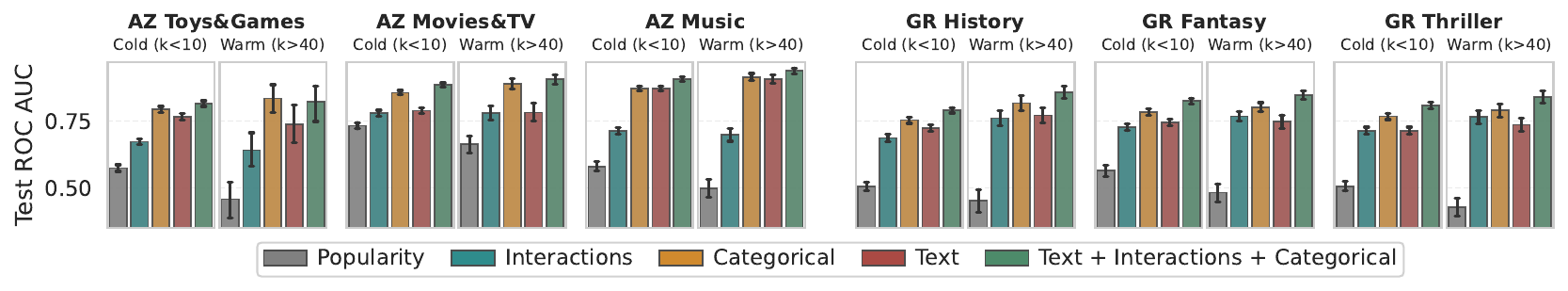}
    \caption{\textbf{[Test]} ROC AUC for cold-start ($k < 10$) and warm-start ($k > 40$) users, as in Figure~\ref{fig:results_cold_warm_ndcg10}.}
    \label{fig:results_cold_warm_rocauc}
\end{figure}

We next check that the all-users comparison is not driven by a single user regime.
Figures~\ref{fig:results_cold_warm_ndcg10}, \ref{fig:results_cold_warm_mrr}, \ref{fig:results_cold_warm_recall10}, and~\ref{fig:results_cold_warm_rocauc} disaggregate test users into cold-start ($k < 10$ profile reviews) and warm-start ($k > 40$) cohorts, reporting NDCG@10, MRR, Recall@10, and ROC AUC, respectively.
The qualitative picture carries over to both regimes.
The three-way ensemble remains strongest overall, and no single base representation dominates across datasets in either cohort.
The popularity baseline is the exception, degrading sharply from cold to warm cohorts on every dataset, consistent with data-rich users drifting toward long-tail items (Figure~\ref{fig:book_popularity}).
Warm-start cohorts contain far fewer users, so their estimates carry visibly wider confidence intervals.

\begin{figure}[h!]
    \centering
    \includegraphics[width=1.0\linewidth]{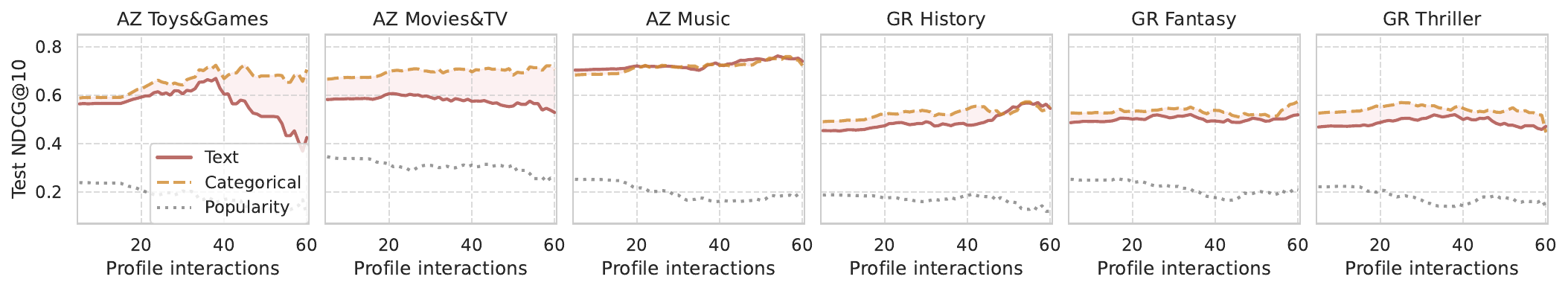}
    \caption{Test-set NDCG@10 by profile length $k$ (number of profile interactions/reviews). Each point averages over test users with profile lengths within $\pm 10$ of $k$, so neighboring windows overlap.
Both representations derive from the same user-authored reviews. The categorical model is trained on dataset-specific data, while the text-based LLM is used zero-shot.}
    \label{fig:results_llm_vs_tabular}
\end{figure}

Beyond the two cohorts, Figure~\ref{fig:results_llm_vs_tabular} compares text against categorical representations across per-user profile lengths (\(k\)).

\subsection{Robustness check: effect of test users' profile data on the categorical model}
\label{app:no_test_user_training}

This subsection stress-tests the categorical model under a deliberately harder evaluation protocol than the one used in the main paper.
In the main comparison, CF and the categorical MLP receive the same profile interactions for each test user.
CF fits the user's latent factors at inference, holding the item factors fixed (fold-in).
Without fold-in CF has no user-specific information and would fall back on the same popularity ranking for everyone.
The MLP fits its shared parameters on training pairs that include these interactions. It personalizes predictions through the user's tag vector.

As an over-cautious robustness check, we next exclude test users altogether when fitting the MLP.
We refit each dataset's selected configuration on the $1{,}000$ validation users alone ($\approx\!70\%$ of the original training pairs), keeping the held-out test interactions fixed.
This \emph{validation-only} fit has a few tens of thousands of validation-user interactions for training (cf.\ Table~\ref{tab:stats_train_degree}), compared with one million for CF.
At inference time, the MLP takes the user tag vector as input, akin to how the zero-shot text model reads the profile in its prompt.
Table~\ref{tab:categorical_robustness} groups models by whether they fit any parameters on test users' profiles.
Note that this validation-only model is held to a standard CF never faces, since CF fits user-side factors on those profiles.

On Amazon, NDCG@10 drops by $0.06$--$0.07$ when test users are excluded from the fit.
The MLP still beats tuned CF-1M on Toys\&Games ($0.54$ vs.\ $0.46$) and Music ($0.64$ vs.\ $0.50$) and matches it to two decimal places on Movies\&TV ($0.61$ vs.\ $0.61$).
On Goodreads the drop is larger ($0.10$--$0.17$ NDCG@10), and the validation-only fit falls below CF-1M on all three genres.

We tested whether this larger drop reflects sparse tag coverage.
Without clustering, each tag is its own feature, so the validation-only fit learns little about tags that no validation user carries.
We find that incomplete tag coverage is most common on Goodreads: only $39$--$46\%$ of Goodreads test users' tag occurrences appear among validation users, against $64$--$67\%$ on Amazon.

\textbf{Clustering tags removes most of the extra Goodreads drop.}
We repeated both fits with tags grouped into $100$ clusters (Appendix~\ref{app:tabular_details}), all of which occur among validation users.
The drop shrinks on every dataset and most on Goodreads, where it falls to $0.04$--$0.06$ NDCG@10, close to Amazon's $0.02$--$0.05$ (Table~\ref{tab:categorical_robustness_k100}).
This suggests that most of the extra Goodreads drop reflects incomplete tag coverage in a training population of $1{,}000$ users.
The drop that remains on every dataset may partly reflect the fact that validation users' tags come from GPT-5-mini and test users' tags from GPT-5.

Excluding test users from training leaves the zero-shot text model unchanged, since it fits no parameters on users.
The validation-only MLP trails it on five of six datasets, the exception being Movies\&TV.
The main-text finding that categorical features match the average performance of the free-form text representation thus applies to models fit on the available profile interactions, not to this restricted fit.
We do not view this check as the right way to compare the models.
Any realistic deployment would fit the model on available profile interactions, as the main results do.

\begin{table*}[t]
\centering
\setlength{\tabcolsep}{3pt}
\caption{\textbf{Robustness check.} User-wise test NDCG@10, MRR, AUC and Recall@10 on Goodreads (\emph{GR}) and Amazon (\emph{AZ}).
Rows distinguish models that fit parameters on test users' profiles from those that do not. None fits on test users' held-out interactions.
The \emph{validation-only fit} trains the MLP on the $1{,}000$ validation users. Like Text, it reads test profiles only at inference.
The main MLP fit (\emph{val.\ + test profiles}) also uses test profiles to train its shared parameters. Tuned CF at 1M uses them for fold-in, fitting user factors at inference as its only source of personalization.
In each column $\Delta$ is the validation-only score minus the val.\ + test score.
All categorical rows use the hyperparameters selected on validation for that dataset.
The Text and CF entries are from Table~\ref{tab:results_full}.}
\label{tab:categorical_robustness}
\begin{tabular}{llcccccccccccc}
\toprule
\multicolumn{2}{l}{\multirow{2}{*}{Preference representation (model)}} & \multicolumn{4}{c}{AZ Toys\&Games} & \multicolumn{4}{c}{AZ Movies\&TV} & \multicolumn{4}{c}{AZ Music} \\
\cmidrule(lr){3-6} \cmidrule(lr){7-10} \cmidrule(lr){11-14}
 & & NDCG & MRR & AUC & R@10 & NDCG & MRR & AUC & R@10 & NDCG & MRR & AUC & R@10 \\
\midrule
\multicolumn{14}{l}{\emph{Not fitted on test users' profiles}} \\
\addlinespace[1pt]
Text & \textit{free-form (ZS LLM)} & 0.567 & 0.818 & 0.771 & 0.522 & 0.584 & 0.822 & 0.800 & 0.540 & 0.713 & 0.922 & 0.880 & 0.662 \\
Categorical \textit{from Text} (MLP) & \textit{validation-only fit} & 0.538 & 0.760 & 0.765 & 0.507 & 0.612 & 0.866 & 0.835 & 0.565 & 0.638 & 0.856 & 0.850 & 0.599 \\
 & \textit{$\Delta$ from val.\ + test} & \llap{$-$}0.057 & \llap{$-$}0.056 & \llap{$-$}0.038 & \llap{$-$}0.051 & \llap{$-$}0.067 & \llap{$-$}0.036 & \llap{$-$}0.036 & \llap{$-$}0.065 & \llap{$-$}0.061 & \llap{$-$}0.043 & \llap{$-$}0.035 & \llap{$-$}0.055 \\
\addlinespace[4pt]
\multicolumn{14}{l}{\emph{Fitted on test users' profile interactions}} \\
\addlinespace[1pt]
Categorical \textit{from Text} (MLP) & \textit{val.\ + test profiles (paper)} & 0.595 & 0.816 & 0.803 & 0.558 & 0.679 & 0.902 & 0.871 & 0.630 & 0.699 & 0.899 & 0.885 & 0.654 \\
Interactions (CF) & \textit{1M, tuned; user factors folded in} & 0.461 & 0.746 & 0.678 & 0.419 & 0.606 & 0.858 & 0.785 & 0.560 & 0.498 & 0.762 & 0.709 & 0.453 \\
\midrule
\multicolumn{2}{l}{\multirow{2}{*}{Preference representation (model)}} & \multicolumn{4}{c}{GR History} & \multicolumn{4}{c}{GR Fantasy} & \multicolumn{4}{c}{GR Thriller} \\
\cmidrule(lr){3-6} \cmidrule(lr){7-10} \cmidrule(lr){11-14}
 & & NDCG & MRR & AUC & R@10 & NDCG & MRR & AUC & R@10 & NDCG & MRR & AUC & R@10 \\
\midrule
\multicolumn{14}{l}{\emph{Not fitted on test users' profiles}} \\
\addlinespace[1pt]
Text & \textit{free-form (ZS LLM)} & 0.464 & 0.742 & 0.734 & 0.433 & 0.497 & 0.778 & 0.747 & 0.455 & 0.479 & 0.763 & 0.720 & 0.436 \\
Categorical \textit{from Text} (MLP) & \textit{validation-only fit} & 0.355 & 0.593 & 0.648 & 0.336 & 0.426 & 0.654 & 0.716 & 0.407 & 0.362 & 0.597 & 0.660 & 0.348 \\
 & \textit{$\Delta$ from val.\ + test} & \llap{$-$}0.150 & \llap{$-$}0.166 & \llap{$-$}0.125 & \llap{$-$}0.137 & \llap{$-$}0.105 & \llap{$-$}0.123 & \llap{$-$}0.077 & \llap{$-$}0.090 & \llap{$-$}0.173 & \llap{$-$}0.189 & \llap{$-$}0.119 & \llap{$-$}0.149 \\
\addlinespace[4pt]
\multicolumn{14}{l}{\emph{Fitted on test users' profile interactions}} \\
\addlinespace[1pt]
Categorical \textit{from Text} (MLP) & \textit{val.\ + test profiles (paper)} & 0.505 & 0.759 & 0.773 & 0.473 & 0.531 & 0.777 & 0.793 & 0.497 & 0.535 & 0.786 & 0.779 & 0.497 \\
Interactions (CF) & \textit{1M, tuned; user factors folded in} & 0.466 & 0.725 & 0.708 & 0.432 & 0.538 & 0.814 & 0.741 & 0.489 & 0.536 & 0.796 & 0.735 & 0.489 \\
\bottomrule
\end{tabular}

\end{table*}

\begin{table}[t]
\centering
\caption{\textbf{Clustering tags removes most of the extra Goodreads drop.}
Change in test NDCG@10 ($\Delta$) of the validation-only fit relative to the val.\ + test fit, with both fits using the full tag vocabulary (the $\Delta$ row of Table~\ref{tab:categorical_robustness}) or both using $100$ tag clusters.
}
\label{tab:categorical_robustness_k100}
\begin{tabular}{lccc}
\toprule
Dataset & $\Delta$, full vocabulary & $\Delta$, $100$ clusters & Reduction [95\% CI] \\
\midrule
AZ Toys\&Games & $-0.057$ & $-0.023$ & $0.034$ [$0.022$, $0.046$] \\
AZ Movies\&TV & $-0.067$ & $-0.035$ & $0.032$ [$0.020$, $0.044$] \\
AZ Music & $-0.061$ & $-0.046$ & $0.016$ [$0.004$, $0.027$] \\
\midrule
GR History & $-0.150$ & $-0.038$ & $0.112$ [$0.096$, $0.129$] \\
GR Fantasy & $-0.105$ & $-0.042$ & $0.063$ [$0.048$, $0.078$] \\
GR Thriller & $-0.173$ & $-0.057$ & $0.115$ [$0.099$, $0.132$] \\
\bottomrule
\end{tabular}
\end{table}

\subsection{LLM querying costs}
\label{app:llm_querying_costs}

GPT-5 generates a preference profile in words for each test user and then scores the user's candidate items.
Scoring alone cost \$4,310.91 for $297{,}600$ test candidate pairs over the six datasets (Table~\ref{tab:llm_querying_costs}).
This works out to $1.45$ cents per pair (95\% CI across the six dataset means, $1.25$--$1.65$ cents).

Profile generation is a one-time preprocessing cost per user.
For the $2{,}968$ profiles with complete GPT-5 API logs, the mean cost was $4.33$ cents per user (\$0.043, 95\% CI \$0.035--\$0.051).

\begin{table}[H]
\centering
\caption{\textbf{GPT-5 user--item scoring costs on the test split.}
Costs are computed from saved API usage metadata.
The last two rows give the total pair count and mean cost per pair (95\% CI across the six dataset means).}
\label{tab:llm_querying_costs}
\begin{tabular}{lrrr}
\toprule
Dataset & Pairs & Cost (USD) & Cents / pair \\
\midrule
AZ Music & 49,250 & 578.99 & 1.18 \\
AZ Movies\&TV & 49,500 & 628.90 & 1.27 \\
AZ Toys\&Games & 49,750 & 759.34 & 1.53 \\
GR Fantasy & 49,850 & 839.02 & 1.68 \\
GR History & 49,300 & 741.52 & 1.50 \\
GR Thriller & 49,950 & 763.13 & 1.53 \\
\midrule
Total / mean & 297,600 & 4,310.91 & 1.45 \\
95\% CI & & & 1.25--1.65 \\
\bottomrule
\end{tabular}
\end{table}

\subsection{Cost and performance across LLMs}
\label{app:llm_cost_vs_performance}

We repeated the AZ Movies\&TV experiment with five other API models in place of GPT-5, both to write the test users' profiles and to score their candidate items (Table~\ref{tab:llm_cost_vs_performance}).
Total API costs differ by roughly two orders of magnitude, from \$11 for GPT-6-luna to \$1,257 for Claude Opus 5.5.
Scoring pairs accounts for 86--94\% of each model's API cost.
Zero-shot AUC ranges from $0.758$ (GPT-5-mini) to $0.831$ (Claude Opus 5.5).
Only Claude Opus 5.5 exceeds GPT-5 ($0.800$).
Similar accuracy can come at very different cost.
GPT-6-astra costs about four times as much as GPT-6.1-sol (\$942 vs. \$223) for almost the same AUC ($0.790$ vs. $0.789$).
The AUC for GPT-6-luna (\$11) is within $0.01$ of each.

Changing the LLM moves the zero-shot scorer far more than the categorical MLP.
Across the six LLMs, the MLP's AUC and NDCG@10 vary by about $0.02$, against $0.07$ and $0.13$ for zero-shot scoring.
Stronger LLMs therefore mainly benefit the zero-shot scorer.
On this dataset the categorical model scores higher than the zero-shot scorer with every LLM, but this should not be read as a general advantage.
Movies\&TV is where the categorical model compares most favorably with the text model in the main results ($0.679$ versus $0.584$ NDCG@10 with GPT-5).
On the other five datasets, the categorical model's NDCG@10 differs from the text model's by $-0.014$ to $+0.056$ (Table~\ref{tab:results}).
The MLP makes no API calls at scoring time, so its only API cost is profile generation (\$1--\$128 for the test users).

\begin{table}[H]
\centering
\caption{\textbf{API cost and test performance of the text pipeline with six LLMs on AZ Movies\&TV.}
Each row uses the listed LLM to generate test users' profiles (Profiles) and score their $\approx 50$K candidate pairs zero-shot (Scoring); all else follows the main text (GPT-5; Tables~\ref{tab:results} and~\ref{tab:llm_querying_costs}).
Rows are ordered by total cost at list prices, using token counts from the API.
GPT-6-astra costs more per token than Claude Opus 5.5 but uses far fewer reasoning tokens.
Reasoning effort is the provider default except for GPT-6.1-sol (high).
Metrics are user-wise ($990$--$1{,}000$ test users per run after content filtering; \S\ref{app:representation_stats}).
The categorical MLP uses the validation-selected configuration (\S\ref{app:tabular_details}); its validation users' profiles come from GPT-5-mini (GPT-5 and GPT-5-mini rows) or GPT-6-luna (other rows).}
\label{tab:llm_cost_vs_performance}
\begin{tabular}{lrrrcccc}
\toprule
 & \multicolumn{3}{c}{API cost (USD)} & \multicolumn{2}{c}{Free-form (ZS LLM)} & \multicolumn{2}{c}{Categorical (MLP)} \\
\cmidrule(lr){2-4} \cmidrule(lr){5-6} \cmidrule(lr){7-8}
Model & Profiles & Scoring & Total & AUC & NDCG@10 & AUC & NDCG@10 \\
\midrule
GPT-6-luna & 1.31 & 9.23 & 10.54 & 0.781 & 0.560 & 0.863 & 0.667 \\
GPT-5-mini & 4.89 & 72.11 & 77.00 & 0.758 & 0.525 & 0.868 & 0.676 \\
GPT-6.1-sol & 28.33 & 194.21 & 222.54 & 0.789 & 0.579 & 0.863 & 0.673 \\
\textbf{GPT-5 (main text)} & 46.58 & 628.90 & 675.48 & 0.800 & 0.584 & 0.871 & 0.679 \\
GPT-6-astra & 128.30 & 813.37 & 941.67 & 0.790 & 0.580 & 0.857 & 0.665 \\
Claude Opus 5.5 & 91.36 & 1,165.99 & 1,257.35 & 0.831 & 0.653 & 0.873 & 0.686 \\
\bottomrule
\end{tabular}
\end{table}

\begin{figure}[h!]
    \centering
    \includegraphics[width=\linewidth,trim=1em 1em 1em 1em,clip]{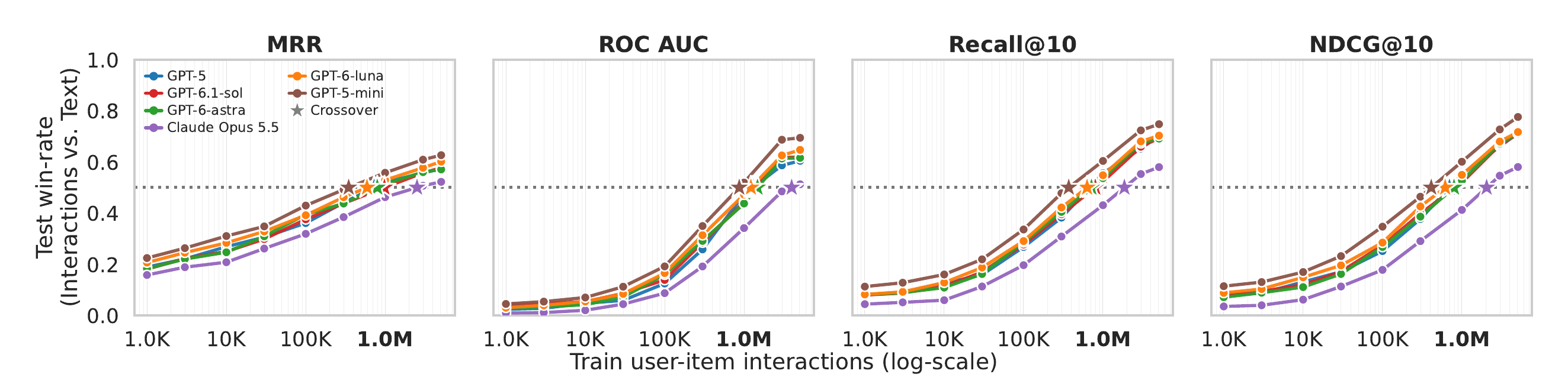}
    \caption{\textbf{The CF--text crossover holds across LLMs.} Per-user test win-rate of Interactions (CF) over Text on AZ Movies\&TV, as in Figure~\ref{fig:results_llm_vs_cf}, with one line per LLM (Table~\ref{tab:llm_cost_vs_performance}). The horizontal line marks parity ($50\%$ win-rate); stars mark each LLM's crossover. Win-rates use the test users common to the CF and LLM runs ($990$--$1{,}000$). Each LLM is compared against its own CF sweep.}
    \label{fig:winrate_multi_llm}
\end{figure}

Figure~\ref{fig:winrate_multi_llm} repeats the win-rate analysis of Figure~\ref{fig:results_llm_vs_cf} on AZ Movies\&TV for each of these LLMs.
Across LLMs and the four metrics, CF reaches parity at $0.3$--$4$M training interactions ($0.7$--$1.3$M for GPT-5).
The crossover comes earliest for GPT-5-mini ($0.4$M on NDCG@10) and latest for Claude Opus 5.5 ($2$M on NDCG@10 and $4$M on AUC).

\subsection{Hyperparameter search}
\label{app:ablations}

\begin{figure}[h!]
    \centering
    \includegraphics[width=\linewidth]{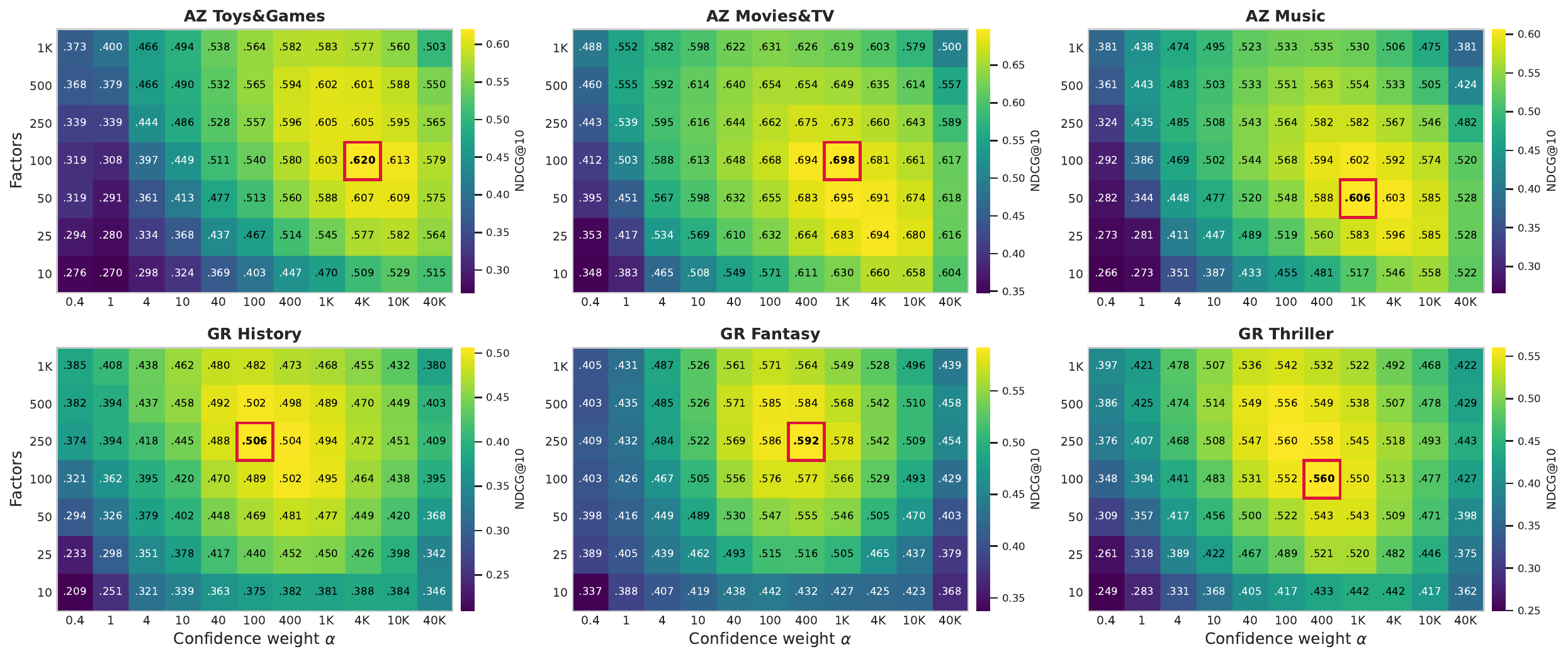}
    \caption{\textbf{[All six datasets, Validation]} Collaborative-filtering hyperparameter search: validation NDCG@10 across the number of latent factors and the confidence weight $\alpha$, trained on the full train pool.
    Each panel has its own color scale.
    Cells give the best score over regularization settings, with the dataset optimum boxed in crimson.}
    \label{fig:cf_hparam_heatmaps}
\end{figure}

Both trained model families, collaborative filtering (Interactions) and the supervised MLP (Categorical), are tuned on validation NDCG@10. The selected configurations are then evaluated on test data and reported in the main text.
The text representation involves no tuning. The LLM is used zero-shot with a fixed prompt.
Tables~\ref{tab:hparams_cf} and~\ref{tab:hparams_mlp} report the searched hyperparameter grids, and Figure~\ref{fig:cf_hparam_heatmaps} the corresponding CF validation scores on all six datasets.

\paragraph{Collaborative filtering}
This was our largest search.
For each of nine training-set caps we tried all $7 \times 11 \times 2 = 154$ configurations in Table~\ref{tab:hparams_cf}, or $1{,}386$ validation runs per dataset ($\approx\!8.3$K in all).
For the full training pool, Figure~\ref{fig:cf_hparam_heatmaps} plots the best validation score over regularization settings at each combination of the two most influential parameters, the number of latent factors and the confidence weight $\alpha$.
Each dataset has a single broad optimum.
Scores vary smoothly and depend more on $\alpha$ than on the number of factors, particularly on Amazon.
For both factors and $\alpha$ the optima lie strictly inside the grid on all six datasets.
The best factors fall in $50$--$250$ (searched range $10$--$1{,}000$) and the best $\alpha$ in $100$--$4{,}000$ (searched range $0.4$--$40{,}000$).
The same grid is swept at every training-set size.
The main comparisons use the settings selected separately at $1$M and $100$K interactions.

\begin{table}[tb]
\centering
\small
\caption{\textbf{Collaborative filtering (implicit-feedback ALS): hyperparameter search space.}
All $154$ combinations are swept per dataset and size cap; caps above the full pool clamp to it.}
\label{tab:hparams_cf}
\begin{tabular}{l p{0.58\linewidth}}
\toprule
\textbf{Hyperparameter} & \textbf{Searched values} \\
\midrule
Latent factors & 10; 25; 50; 100; 250; 500; 1{,}000 \\
Confidence weight $\alpha$ & 0.4; 1; 4; 10; 40; 100; 400; 1{,}000; 4{,}000; 10{,}000; 40{,}000 \\
Regularization $\lambda$ & 0.01; 0.1 \\
ALS iterations & 100 (fixed) \\
Train interactions (cap) & 1K; 3K; 10K; 30K; 100K; 300K; 1M; 3M; 10M \\
\bottomrule
\end{tabular}
\end{table}

\paragraph{Supervised categorical MLP}
We fit each MLP configuration on the profile interactions of the $1{,}000$ validation users and score their candidates on the held-out task.
We then refit the configuration with the highest validation NDCG@10 on the full MLP training set (\S\ref{app:representation_stats}, Table~\ref{tab:stats_train_degree}) for testing.
Tuning the architecture and regularization of the categorical model (search grid in Table~\ref{tab:hparams_mlp}) helps only marginally.
The default is a single hidden layer of $64$ units with L2 penalty $10^{-4}$.
On all six datasets, moving from this default to the validation-selected configuration improves validation NDCG@10 by under $0.013$, and changes \emph{test} NDCG@10 by at most $0.018$ (mean $+0.010$).
On one dataset the default even does slightly better, as can happen with disjoint validation and test users.
Collaborative filtering, by contrast, gains $+0.11$ to $+0.16$ test NDCG@10 from the same default-to-tuned move (mean $+0.145$), roughly an order of magnitude more.
Hyperparameter search is therefore far more consequential there (Table~\ref{tab:default_vs_best}).
For the categorical model, the axis that matters substantially is the tag-cluster granularity.
Finer granularities help, and the unclustered full vocabulary is at least as good as the best number of clusters on every dataset, so model selection retains it throughout.

\begin{table}[tb]
\centering
\small
\caption{\textbf{Supervised categorical MLP: hyperparameter search space.}
We vary the cluster count for the two architectures $[64]$ and $[128]$ with L2 fixed at $10^{-4}$.
We vary hidden layers and L2 jointly at $1{,}000$ clusters, $2{,}000$ clusters and the full vocabulary.
Both grids include all negative-sampling settings.}
\label{tab:hparams_mlp}
\begin{tabular}{l p{0.58\linewidth}}
\toprule
\textbf{Hyperparameter} & \textbf{Searched values} \\
\midrule
Tag clusters & 5; 10; 25; 50; 100; 250; 500; 1{,}000; 2{,}000; full vocabulary (no clustering) \\
Hidden layers & $[32]$; $[64]$; $[64, 32]$; $[128]$ \\
L2 penalty & $10^{-4}$; $10^{-3}$; $10^{-2}$; $0.1$ \\
Negative sampling & uniform; popularity-weighted \\
Negatives per positive & 5; 10; 20; 50 \\
\bottomrule
\end{tabular}
\end{table}

\begin{table}[tb]
\centering
\small
\caption{\textbf{Default architecture/regularization vs.\ tuned hyperparameters (test NDCG@10).}
For each model $\Delta$ is test NDCG@10 at the settings selected by validation NDCG@10 minus test NDCG@10 at the defaults.
For the MLP we keep the full vocabulary and the selected negative sampling scheme fixed. The default MLP has one hidden layer of $64$ units and an L2 penalty of $10^{-4}$.
For CF we train both fits on $1$M interactions. The implicit-ALS defaults are $100$ factors, $\lambda=0.01$, $\alpha=1$ and $15$ iterations.
With disjoint validation and test users, the defaults can outperform the tuned configuration on test (negative $\Delta$ on AZ Music).}
\label{tab:default_vs_best}
\begin{tabular}{l ccc ccc}
\toprule
 & \multicolumn{3}{c}{Categorical (MLP)} & \multicolumn{3}{c}{Interactions (CF)} \\
\cmidrule(lr){2-4} \cmidrule(lr){5-7}
Dataset & Default & Tuned & $\Delta$ & Default & Tuned & $\Delta$ \\
\midrule
AZ Toys\&Games & 0.586 & 0.595 & $+0.009$ & 0.299 & 0.461 & $+0.162$ \\
AZ Movies\&TV  & 0.661 & 0.679 & $+0.018$ & 0.458 & 0.606 & $+0.148$ \\
AZ Music       & 0.701 & 0.699 & $-0.002$ & 0.349 & 0.498 & $+0.149$ \\
GR History     & 0.491 & 0.505 & $+0.014$ & 0.355 & 0.466 & $+0.111$ \\
GR Fantasy     & 0.526 & 0.531 & $+0.005$ & 0.392 & 0.538 & $+0.146$ \\
GR Thriller    & 0.521 & 0.535 & $+0.014$ & 0.382 & 0.536 & $+0.154$ \\
\midrule
Mean           & 0.581 & 0.591 & $+0.010$ & 0.373 & 0.518 & $+0.145$ \\
\bottomrule
\end{tabular}
\end{table}

\subsection{Leakage and memorization}
\label{app:memorization}

For each candidate item we exclude the evaluation user's own review and take community reviews only from the training split to prevent direct leakage.

GPT-5 may have encountered the reviews in pretraining, as both corpora were already public.
The public files give opaque user and item IDs for each interaction.
The scoring prompt gives no user ID or interaction dates (Prompts~\ref{box:user_book_pred_system_msg} and~\ref{box:user_book_pred_template}).
It includes the item description and training users' reviews. The only user-specific input is an LLM-generated profile.
To retrieve a user's held-out interactions, GPT-5 would have to recognize the reviews summarized in the profile, identify their author, recall the author's interaction records and match the item IDs to titles in the prompt.

Popularity is the item-level statistic a pretrained model is most likely to have learned.
Popularity-weighted sampling of negatives limits any advantage from this information, and the explicit popularity baseline trails the text model on every dataset (Table~\ref{tab:results}).
The categorical pipeline matches GPT-5 scoring on average while ranking items with an open-source embedding model and a lightweight supervised scorer fit only on this study's data.
It also forces all user-side signal through $16.6$ human-readable tags on average (\S\ref{app:tabular_details}).
That the match survives this compression indicates the profile text encodes preference categories that generalize, rather than pointers to specific items.
These results suggest that memorization of individual interactions explains little of the text model's performance.

The profile's contribution also holds up when name matching and item knowledge are controlled for (Table~\ref{tab:beyond_name_matching}).
Ranking candidates solely by whether the profile names their title, series or author (brand or artist on Amazon) yields AUC $0.52$--$0.63$, compared with $0.72$--$0.88$ for the text model.
Removing all matching candidates, including those with a name match only in the reviews used to build the profile, lowers the text model's AUC by only $0.01$--$0.04$.
Each candidate's description is identical for every test user it is shown to, which fixes its shown reviews, its popularity, and anything the model knows or memorized about it.
Differences in how the text model scores the same item across users therefore come from their profiles, and they track which users interacted with it (item-wise AUC $0.71$--$0.83$ on descriptions with no name match for any of these users).
\begin{table}[tb]
\centering
\small
\caption{\textbf{AUC with name matches removed or used alone (GPT-5, test users).}
Name match: the candidate's author (Amazon: brand or artist), series, or title appears, by string match, in the user's profile or in the reviews it was built from; the name-match scorer ranks candidates only by whether the profile names them.
Item-wise AUC: for each description shown to both users who interacted with the item and users who did not, the AUC of their within-user score percentiles, averaged over descriptions with no name match for any of these users.}
\label{tab:beyond_name_matching}
\begin{tabular}{lll cccccc}
\toprule
 & & & \multicolumn{3}{c}{Amazon} & \multicolumn{3}{c}{Goodreads} \\
\cmidrule(lr){4-6} \cmidrule(lr){7-9}
AUC & Scorer & Candidates & Toys\&Games & Movies\&TV & Music & History & Fantasy & Thriller \\
\midrule
Per-user & Text & all & 0.771 & 0.800 & 0.880 & 0.734 & 0.747 & 0.720 \\
Per-user & Text & no name match & 0.731 & 0.790 & 0.861 & 0.723 & 0.715 & 0.685 \\
Per-user & Name match & all & 0.631 & 0.524 & 0.593 & 0.534 & 0.562 & 0.570 \\
Item-wise & Text & no name match & 0.716 & 0.774 & 0.833 & 0.741 & 0.729 & 0.708 \\
\bottomrule
\end{tabular}
\end{table}
The worked example in \S\ref{app:prompt_templates} illustrates the mechanism qualitatively.
The score gap between two same-genre candidates by the same author is consistent with the reader's stated tastes and cannot be explained by matching on author or genre alone (Prompts~\ref{box:user_book_pred_example} and~\ref{box:user_book_pred_example_b}).
What remains is the LLM's general knowledge of items and their reception, which is part of what we test.
Collaborative filtering receives the analogous item-side signal through its one million training interactions.

\FloatBarrier
\section{LLM prompting details}
\label{app:llm_prompts}

\subsection{Prompt templates and worked examples}
\label{app:prompt_templates}

Where the API permits, we send a system message and a user message (\texttt{messages=[\{role: system\}, \{role: user\}]}).
Placeholders normally use double braces and dot notation, e.g., \texttt{\{\{user.top\_authors\}\}}.
Some, such as \texttt{\{\{book.description\}\}} and \texttt{\{\{review.description\}\}}, stand for sub-templates.
All examples use the same Goodreads \textit{Mystery, Thriller \& Crime} reader.
The profile generated with Prompt~\ref{box:profile_generation_example} fills \texttt{\{\{user.text\_profile\}\}} in scoring Prompts~\ref{box:user_book_pred_example} and~\ref{box:user_book_pred_example_b}.

\begin{promptbox}[label={box:book_description_template}]{[Template] Book Description}
- Title: \{\{ book.title \}\};

- Author(s): \{\{ ", ".join(a.name for a in book.authors) \}\};

- Published: \{\{ book.publication\_month \}\} \{\{ book.publication\_year \}\};

- Pages: \{\{ book.num\_pages \}\};

- Genres: \{\{ ", ".join(g for g in book.genres) \}\};
\newline

- Summary:

\{\{ book.description \}\};
\newline

- Community User Reviews:

	1. \{\{ community\_review\_1 \}\}

	2. \{\{ community\_review\_2 \}\}

	[...]
\end{promptbox}

For scoring, we include up to five community reviews from the training split, ranked by helpful votes and excluding the target user's review.
Each is rendered with the Book Review Description sub-template (Prompt~\ref{box:book_review_desc_template}).
For profile generation, \texttt{book.describe(concise=True, max\_reviews=0)} puts just the title, author(s), genres and summary on one line, separated by pipes.
It omits publication metadata and community reviews.

\begin{promptbox}[label={box:book_review_desc_template}]{[Template] Book Review Description}
Review: \{\{ review.text \}\} | Likes: \{\{ review.n\_votes \}\} | Comments: \{\{ review.n\_comments \}\} | User rating: \{\{ review.rating \}\} (out of 5 stars).
\end{promptbox}

We omit missing fields and truncate reviews at $10{,}000$ characters.
The same template formats the user's reviews for profile generation and community reviews for scoring.

With \texttt{max\_reviews=0}, each book's entry in the profile-generation prompt contains only the concise book description and the user's own review.
If the LLM generates the user profile \(Y\) from input text \(X\) alone, all information in \(Y\) about latent preferences \(\Theta\) comes from \(X\).
By the data-processing inequality, \(I(\Theta;Y)\le I(\Theta;X)\)~\citep{cover1991elements}.

\begin{promptbox}[label={box:profile_generation_template_sys}]{[Template] User Reading Profile Generation (System message)}
You are a book analysis expert who synthesizes a user's reading preferences based on their complete history of book reviews and ratings.

- Carefully examine the user's past reviews and ratings to identify recurring themes in what they enjoy and dislike in books.

- Look for specific patterns in favored genres, writing styles, narrative structures, themes, character types, pacing, or any other distinctive elements.

- If the user predominantly reads a particular author, book series, or subgenre, mention it explicitly.

- Write the response in a conversational style across three concise paragraphs in the first person, as if the user themselves is summarizing their tastes. Describe both what they like and what they dislike (if any). Avoid starting sentences with phrases like "Based on my reading history" - instead, use direct and natural expressions such as "I like..." or "I prefer...".

- At the end, on a separate line, include overarching tags, attributes, and key characteristics of the user's reading preferences in a comma-separated list within square brackets, as in the following format: "[<tag1>, <tag2>, ...]".

The write-up should be clear and natural, capturing the user's voice while being informative. Avoid redundancy and focus on the most defining aspects of their reading preferences. This write-up will later be used to make personalized book recommendations.
\end{promptbox}

\begin{promptbox}[label={box:profile_generation_template_user}]{[Template] User Reading Profile Generation (User message)}
User has read \{\{ user.num\_books \}\} books and gave an average rating of \{\{ user.avg\_rating \}\} (out of 5).
\newline

Their most read genres are \{\{ ", ".join(user.top\_genres) \}\}:

- \{\{ genre \}\}: User read \{\{ genre.count \}\} book(s), and gave an average star rating of \{\{ genre.avg\_rating \}\}.

[...]
\newline

Their most read authors are \{\{ ", ".join(user.top\_authors) \}\}:

- \{\{ author \}\}: User read \{\{ author.count \}\} book(s), and gave an average star rating of \{\{ author.avg\_rating \}\}.

[...]
\newline

User's past books read and reviewed (from oldest to most recent read):

- \{\{ book\_1.describe(concise=True, max\_reviews=0) \}\} | User's \{\{ review\_1 \}\}.

- \{\{ book\_2.describe(concise=True, max\_reviews=0) \}\} | User's \{\{ review\_2 \}\}.

[...]
\end{promptbox}

Prompt~\ref{box:profile_generation_example} is the user message for one Goodreads \textit{Mystery, Thriller \& Crime} reader, paired with the system message in Prompt~\ref{box:profile_generation_template_sys}.
We show the statistics header and one of the $5$ books, paraphrase its review and mark cuts with [...].
The full generated profile becomes this user's \texttt{\{\{user.text\_profile\}\}} for scoring and is printed in Prompt~\ref{box:user_book_pred_example}.

\begin{promptbox}[label={box:profile_generation_example}]{[Example] User Reading Profile Generation (User message)}
User has read 5 books and gave an average rating of 2.2 (out of 5).
\newline

Their most read genres are mystery, thriller, crime, fiction:

- Mystery, thriller, crime: User read 5 book(s), and gave an average star rating of 2.2.

- Fiction: User read 4 book(s), and gave an average star rating of 2.0.
\newline

Their most read authors are Mary Kubica, Laura Lippman, Sue Grafton:

- Mary Kubica: User read 1 book(s), and gave an average star rating of 3.0.

- Laura Lippman: User read 1 book(s), and gave an average star rating of 2.0.

- Sue Grafton: User read 1 book(s), and gave an average star rating of 3.0.
\newline

User's past books read and reviewed (from oldest to most recent read):

[...]

- Title: After I'm Gone | Author(s): Laura Lippman | Genres: mystery, thriller, crime, fiction | Summary: [...] | User's Review: No character was sympathetic or easy to root for, greed dominated the plot, and the ending brought no sense of closure. | Likes: 0 | Comments: 0 | User rating: 2 (out of 5).

[...]
\end{promptbox}

\begin{promptbox}[label={box:user_book_pred_system_msg}]{[Template] User--Book Interaction Scoring (System message)}
You are a book recommendation expert. Specifically, you analyze a user's explicit reading preferences to provide a recommendation score for a given book. Your goal is to maximize user engagement.
First, carefully examine the user's reading preferences, as provided in their own words. Identify key themes, genres, writing styles, and other elements that influence their enjoyment of books.
Then, analyze the given book based on its summary, genre, themes, style, and other users' written reviews. Compare its characteristics to the user's stated preferences.
Use your own knowledge of the given book and the book market to assess how well this book aligns with what the user enjoys.
Think step-by-step and reason through your response. Finally, output a recommendation score for the given book between 0 and 10. Your answer must strictly follow the format "[[RECOMMENDATION\_SCORE]]", where "[[0]]" means the user is unlikely to read the book at all and "[[10]]" means the user is certain to read the book.
\end{promptbox}

\begin{promptbox}[label={box:user_book_pred_template}]{[Template] User--Book Interaction Scoring (User message)}
User reading preferences:

\{\{ user.text\_profile \}\}
\newline

Book description:

\{\{ book.describe(max\_reviews=5) \}\}
\newline

How likely is it that the user will read this book next?
\end{promptbox}

We format the book description with Prompt~\ref{box:book_description_template} and generate \texttt{\{\{user.text\_profile\}\}} with Prompt~\ref{box:profile_generation_example}. Only the system message (Prompt~\ref{box:user_book_pred_system_msg}) specifies the \texttt{[[RECOMMENDATION\_SCORE]]} format ($0$--$10$).
For each parsed score $s \in \{0,\dots,10\}$ we set the read probability to $p = s/10$.

In Prompts~\ref{box:user_book_pred_example} and~\ref{box:user_book_pred_example_b}, two thrillers by the same author receive very different scores for the reader in Prompt~\ref{box:profile_generation_example}.
Both runs pair the user message template in Prompt~\ref{box:user_book_pred_template} with the system message in Prompt~\ref{box:user_book_pred_system_msg}, varying only the book.
We print the profile generated with Prompt~\ref{box:profile_generation_example} in full in Prompt~\ref{box:user_book_pred_example} and abbreviate it to \texttt{\{\{user.text\_profile\}\}} in Prompt~\ref{box:user_book_pred_example_b}.
For publication we excerpt community reviews in prompt order, keeping sentences about characters, twists or the ending and marking cuts with [...].
The first \textit{Sharp Objects} review, written in romanized Arabic and mentioning \textit{Gone Girl}, is cut entirely.

\begin{promptbox}[label={box:user_book_pred_example}]{[Example] User--Book Interaction Scoring (User message, Sharp Objects)}
User reading preferences:

I gravitate to mystery/thriller/crime, especially when there's a competent, complex female lead I can actually root for. I'm fine with unreliable narrators when they earn my empathy, but if a protagonist is grating or uniformly unpleasant, I lose interest fast. Series can be fun\textemdash{}Kinsey Millhone scratches that itch\textemdash{}even if some entries feel thin or padded.
\newline

I want clever, earned twists and psychological nuance. Straight-line suspense with no surprises leaves me cold, and contrived setups or over-detailed filler pull me out of the story. Villains should feel human and plausible; cartoon sadism or romanticizing abuse (like turning a kidnapping into ``true love'') is an instant turn-off.
\newline

Closure matters. If motivations don't add up or key consequences are hand-waved, I finish frustrated rather than satisfied. Stories drenched in greed and populated by uniformly unlikeable characters make it hard to care; I prefer moral complexity with at least a sliver of redemption. I've had better luck with Mary Kubica and Sue Grafton than with Laura Lippman, B.A. Paris, or Ruth Ware, and I'm a tough grader who won't hesitate to DNF when those core preferences aren't met.
\newline

[mystery/thriller/crime, character-driven, empathetic protagonists, unreliable narrator only if sympathetic, plausible villains, earned twists, psychological depth, realistic motivations, satisfying closure, minimal filler, series-friendly, female leads, low tolerance for contrivance, avoids romanticized abuse, dislikes uniformly unlikeable casts, tough grader, DNF-prone]
\newline

Book description:

- Title: Sharp Objects;

- Author(s): Gillian Flynn;

- Published: 2006;

- Pages: 396;

- Genres: mystery, thriller, crime, fiction;

- Summary:

Fresh from a brief stay at a psych hospital, reporter Camille Preaker faces a troubling assignment: she must return to her tiny hometown to cover the murders of two preteen girls. [...];

- Community User Reviews:

	1. Review: [...] | Likes: 155 | Comments: 32 | User rating: 4 (out of 5).

	2. Review: [...] I hated every single character with a passion and the book made me have aggressive thoughts towards them. And yet, I was somehow rooting for the main character [...] the ending was rushed. [...] | Likes: 24 | Comments: 10 | User rating: 4 (out of 5).

	3. Review: This book was so twisted it was so good! [...] | Likes: 24 | Comments: 0 | User rating: 4 (out of 5).

	4. Review: These are some seriously disturbed women. [...] | Likes: 17 | Comments: 1 | User rating: 4 (out of 5).

	5. Review: [...] Except, in this book of hers, I actually liked the main character, and was really rooting for her. [...] | Likes: 15 | Comments: 5 | User rating: 4 (out of 5).
\newline

How likely is it that the user will read this book next?
\end{promptbox}

\begin{promptbox}[label={box:user_book_pred_example_b}]{[Example] User--Book Interaction Scoring (User message, Gone Girl)}
User reading preferences:

\{\{ user.text\_profile \}\}
\newline

Book description:

- Title: Gone Girl;

- Author(s): Gillian Flynn;

- Published: June 2012;

- Pages: 578;

- Genres: mystery, thriller, crime;

- Summary:

On a warm summer morning in North Carthage, Missouri, it is Nick and Amy Dunne's fifth wedding anniversary. [...] Nick's clever and beautiful wife disappears. [...];

- Community User Reviews:

	1. Review: [...] Nick in particular was a very hard read. I didn't find myself liking him or even feeling sorry for him [...] suffice it to say I failed to be impressed by the end. [...] | Likes: 104 | Comments: 36 | User rating: 3 (out of 5).

	2. Review: [...] I found myself not liking either character. They were very flawed people to me with not an ounce of a redeeming quality. [...] this story had me so engrossed and was so far from predictable. That ending just left me feeling so uneasy. [...] | Likes: 93 | Comments: 133 | User rating: 5 (out of 5).

	3. Review: [...] There were so many twists and turns and I could not put this book down!!! [...] The ending left me a little deflated, but after reflection, the ending was consistent with keeping the storyline unpredictable. [...] | Likes: 10 | Comments: 0 | User rating: 5 (out of 5).

	4. Review: [...] He (Nick) is such a jerk...egotistical freak!! Amy's parents are so twisted and yet, she seems so normal. I like her. [...] | Likes: 9 | Comments: 3 | User rating: 5 (out of 5).

	5. Review: [...] Darn, Amy WAS Amazing. She did amaze me with how crazy her brain can work. [...] | Likes: 9 | Comments: 1 | User rating: 4 (out of 5).
\newline

How likely is it that the user will read this book next?
\end{promptbox}

The held-out labels record that this user read \textit{Sharp Objects} but not \textit{Gone Girl}. The model scores them $7$ and $3$, respectively.
Both are thrillers by Flynn, with nearly identical genre labels, and the profile names neither Flynn nor any of her titles or characters.
Genre and author matching alone cannot account for the difference.
The ratings shown for \textit{Gone Girl} average higher, yet two reviews echo the profile's objections to ``uniformly unlikeable characters'' and endings without closure (``not an ounce of a redeeming quality'' and ``I failed to be impressed by the end'').
For other test users whose profiles omit Flynn, the same \textit{Gone Girl} description scores $5.6$ on average.
We chose the pair for clarity, and the gap ties for the largest among the $48$ test users shown both books (median $0$).
Each score is a single sample. For the aggregate tests see Table~\ref{tab:beyond_name_matching}.
Item knowledge may also contribute, since one of the user's own reviews, which the scorer does not see, says a disappointing novel by B.A.~Paris, whom the profile names, was ``touted as the `next Gone Girl'\,''.

\paragraph{Item tag retrieval (embedding model)}
We use the instruction below for retrieval in the tag space of \S\ref{app:tabular_details}, with no text generation.
We append the Book Description (Prompt~\ref{box:book_description_template}, including up to five sampled community reviews), embed the query with \texttt{Qwen3-Embedding-8B}~\citep{qwen3embedding} and assign the item its five nearest tags by cosine similarity.

\begin{promptbox}[label={box:tag_query_template}]{[Template] Tag Retrieval Query for Goodreads Datasets}
Instruct: Given a book description and user reviews, retrieve relevant tags that match the book.

Book description:
\{\{book\_description\}\}
\end{promptbox}

The book-centric prompts and worked examples in this section, including this query, have Amazon counterparts that substitute ``product'' for ``book'', leaving the structure unchanged.

\end{document}